\documentclass[sigconf,nonacm]{acmart}

\usepackage{graphicx}
\usepackage{array}
\usepackage{float}
\usepackage{url}
\usepackage[vlined,boxed,commentsnumbered]{algorithm2e}
\usepackage{algorithmicx}
\usepackage[noend]{algpseudocode}
\usepackage{enumitem}
\usepackage{subcaption}
\usepackage{tabularx}
\usepackage{multirow}
\usepackage{booktabs}
\usepackage{xcolor}
\usepackage{cryptocode}

\makeatletter
\newcounter{Functionality}
\newenvironment{Functionality}[1][htb]
  {% Update algorithm name
   \let\c@algocf\c@Functionality% Update algorithm counter
   \begin{algorithm}[#1]%
  }{\end{algorithm}}
\makeatother

\begin{document}

\title{Efficient Helper-Assisted Three-Party Sorting for 2-out-of-2 Additive Sharing}

\author{\c{S}eyma Selcan Ma\u{g}ara}
\affiliation{%
  \department{Medical Data Privacy and Privacy-Preserving ML, Dept. of Computer Science}
  \institution{University of T\"{u}bingen}
  \city{T\"{u}bingen}
  \country{Germany}}
\email{seyma-selcan.magara@uni-tuebingen.de}

\author{Ali Burak \"{U}nal}
\affiliation{%
  \department{Medical Data Privacy and Privacy-Preserving ML, Dept. of Computer Science}
  \institution{University of T\"{u}bingen}
  \city{T\"{u}bingen}
  \country{Germany}}
\email{ali-burak.uenal@uni-tuebingen.de}

\author{Mete Akg\"{u}n}
\authornote{Corresponding author.}
\affiliation{%
  \department{Medical Data Privacy and Privacy-Preserving ML, Dept. of Computer Science}
  \institution{University of T\"{u}bingen}
  \city{T\"{u}bingen}
  \country{Germany}}
\email{mete.akguen@uni-tuebingen.de}

% import required packages here:

%--------------------------------------------------------------
% Notations used in CECILIA
\newcommand{\fw}{CECILIA}
\newcommand{\app}{Sort}
\newcommand{\numbit}{\ell} % represents the number of bits for the whole number

% setup variables
\newcommand{\party}{\mathcal{P}} % represents the parties in CECILIA
\newcommand{\helper}{helper} % represents the helper in CECILIA
\newcommand{\Helper}{Helper} % represents the helper in CECILIA
\newcommand{\inp}{a} % represents the number of bits for the whole number
\newcommand{\inpvec}{\Vec{a}}
\newcommand{\arrlen}{m} %number of elements to be sorted. array length

%Share formats. Parameters are respectively: var, index of the element, index of the bit if exist, share number
\newcommand{\bshare}[4]{\langle {#1^{#2}} \rangle^{{#3}}_{B_{#4}}} %boolean share format
\newcommand{\ashare}[5]{\langle #1^{#2}_{#5} \rangle^{{#3}}_{A_{#4}}}  %arithmetic share format. 
\newcommand{\pshare}[4]{\langle {#1^{#2}} \rangle^{{#3}}_{P_{#4}}}  %permutation share format

\newcommand{\bsharevector}[4]{\langle \Vec{#1}^{#2} \rangle^{{#3}}_{B_{#4}}} %boolean share format
\newcommand{\asharevector}[5]{\langle \Vec{#1}^{#2}_{#5} \rangle^{{#3}}_{A_{#4}}} %boolean share format

\newcommand{\vect}[3]{\Vec{#1}^{#2}_{#3}}

% masking variables
\newcommand{\comPerm}{\Vec{\pi}} % Common masking permutation pi
\newcommand{\crn}{r} % common random numbers
\newcommand{\crb}{\rho} %common random bits
\newcommand{\rb}{\Vec{r}} %random bits
\newcommand{\rn}{\Vec{r}}
\newcommand{\map}{M}

%permutations
\newcommand{\permG}{\Vec{\Delta}}
\newcommand{\permC}{\Vec{\delta}}
\newcommand{\perm}[2]{#1 \circ #2} %permutation operation
\newcommand{\xor}[2]{#1 \oplus #2} %permutation operation
\newcommand{\sortedbits}{\Vec{\gamma}}

%functions and protocols
\newcommand{\genperm}{\mathrm{GenBitPerm}}
\newcommand{\gensortperm}{\mathrm{GenSortPerm}}
\newcommand{\gensortpermmal}{\mathrm{GenSortPermMalicious}}
\newcommand{\genrandperm}{\mathrm{GenRandPerm()}}
\newcommand{\gencomrandperm}{\mathrm{GenComRandPerm()}}
\newcommand{\AtoB}{\mathrm{A2B}}
\newcommand{\BtoA}{\mathrm{B2A}}
\newcommand{\AtoP}{\mathrm{A2P}}
\newcommand{\applyperm}{\mathrm{ApplyBitPerm}}
\newcommand{\applypermall}{\mathrm{ApplyPerm}}
\newcommand{\applypermallExt}{\mathrm{ApplyPerm128Bit}}
\newcommand{\compperm}{\mathrm{CompPerm}}
\newcommand{\comppermmal}{\mathrm{CompPermMalicious}}
\newcommand{\boolsub}{\mathrm{BooleanSubtract}}
\newcommand{\gencomrand}[2]{\mathrm{GenerateCommonRandom}(#1,#2)}
\newcommand{\mux}{\mathrm{Multiplexer}}
\newcommand{\msb}{\mathrm{MSB}}
\newcommand{\mul}{\mathrm{Multiply}}
\newcommand{\mulExt}{\mathrm{Multiply128Bit}}
\newcommand{\knn}{\mathrm{KnnInference}}
\newcommand{\hh}{\mathrm{HeavyHitters}}
\newcommand{\equals}{\mathrm{Equals}}

\newcommand{\simu}{\mathcal{S}} % simulator
\newcommand{\func}[1]{\mathcal{F}_{#1}} %functionality 
\newcommand{\adv}{\mathcal{A}}

%Heavy Hitters
\newcommand{\threshold}{\tau}

%KNN
\newcommand{\model}{\mathbf{m}}
\newcommand{\query}{\mathbf{q}}
\newcommand{\difference}{\mathbf{d}}
\newcommand{\distance}{\mathbf{e}}
\newcommand{\labels}{\mathbf{l}}
\newcommand{\neighbours}{\mathbf{k}}

%Malicious
\newcommand{\maltriple}{k}
\newcommand{\totaltriple}{n}
\newcommand{\mackey}{\kappa}

% ring and set notations
\newcommand{\ring}{\mathbb{Z}_{2^{64}}}
\newcommand{\ringA}{L} % represents the ring 2^\numbit
\newcommand{\ringB}{K} % represents the ring 2^{\numbit - 1}
\newcommand{\ringC}{V} % represents the ring 67
\newcommand{\ringBool}{B} % represents the ring 67
\newcommand{\setR}{\mathbb{E}} % represents the set of values in real number domain
\newcommand{\setnf}{S} % represents the set of values which can be shown in this number format

\newcommand{\evl}{\Lambda} % scalar mask
\newcommand{\evc}{Q} % scalar mask
\newcommand{\clas}{w} % weights in linear classifier layer

\begin{abstract}
% Privacy-preserving sorting is fundamental for secure data analysis but existing methods often struggle with large-scale, high-precision data common in machine learning. We present an efficient and scalable three-party sorting protocol designed for real-world privacy-preserving applications, providing security for both semi-honest and malicious adversaries with an honest majority. Our method shows significant performance gains, improving scalability and performance by 50\% compared to existing solutions. In practical scenarios, it accelerates AUC with ties computation by up to 7×, enhances heavy-hitters computation with better comparison techniques, and optimizes kNN inference for privacy-preserving machine learning (PPML). Notably, our approach supports 64-bit computations, which is ideal for high-precision tasks, unlike previous methods that were limited to 32-bit. Our protocol uniquely utilizes a 2-out-of-2 additive secret sharing scheme, enhancing compatibility with many prevalent PPML frameworks that often lack specialized, high-performance sorting for this model. Furthermore, we present a novel malicious security mechanism tailored to the distinct challenges of the 2-out-of-2 setting, achieving verifiable computation with minimal overhead. 
% Overall, this work offers a valuable advancement for practical, high-precision, and secure multi-party data analysis.

Sorting is a common operation in privacy-preserving data analysis, but existing protocols can be costly for large arrays of 64-bit values, as used in machine learning and analytics. We present an efficient honest-majority three-party sorting protocol with asymmetric roles. Two proxies hold the data as 2-out-of-2 additive shares, while an online helper assists with conversions and permutation operations. The protocol is semi-honest secure and works natively over 64-bit rings, so it fits privacy-preserving machine learning (PPML) frameworks that already use additive sharing. Our protocol follows the radix-sort and permutation-composition approach used in prior MPC sorting work, but realizes it in the 2-out-of-2 additive sharing setting with a helper. The main challenge is to hide both the data and the sorting permutation from the helper while keeping the permutation in a compact shared form. We also provide an optional verification layer that checks the correctness of the sorted output. A check of the final output alone is not enough, since a deviating helper could add errors during the sort and learn information about the sorting permutation from them. To prevent this, the proxies check the random bits used in the Boolean-to-arithmetic conversion, shuffle the inputs of the multiplexer and use fresh masks when they compose permutations. We then check the output once in replicated sharing, using existing protocols that are secure against one malicious party. If a party deviates, then, except with a small probability, the honest parties either get a correct sort or abort, and the deviating party, a proxy or the helper, learns at most one bit per run, namely the result of the final check. Our implementation sorts ten million 64-bit elements, and for 32-bit inputs it needs up to 39\% less time than the closest prior work. We evaluate the protocol in three applications: heavy hitters, AUC computation with ties, and kNN inference.

%Privacy-preserving sorting is fundamental for secure data analysis, yet existing methods struggle with large-scale, high-precision data common in machine learning. We present an efficient and scalable three-party sorting protocol in the honest-majority setting, built directly on the widely used 2-out-of-2 additive secret-sharing model and operating natively over the ring $\mathbb{Z}_{2^{64}}$. By tailoring radix-sort primitives to this model and avoiding non-native prime-field arithmetic, our protocol sorts tens of millions of 64-bit elements and improves on the existing work by roughly 40\%. We further equip the protocol with a lightweight verification layer providing correctness with abort: honest parties never accept an output that is not a correct sorting of the unmodified inputs, except with negligible probability, at close to semi-honest cost. We do not claim privacy against an active adversary, and instead characterize the residual leakage of the abort channel precisely. We demonstrate the practical impact of our approach on several applications. Our protocol accelerates AUC computation with ties by up to 7×, improves heavy-hitters computation, and optimizes kNN inference for privacy-preserving machine learning. 

\end{abstract}


\maketitle
\section{Introduction}
Sensitive data are often stored at different institutions that cannot share them with each other. Secure multi-party computation (MPC) allows these institutions to compute jointly without revealing their private inputs. Sorting is a common operation in such computations, for example in heavy-hitters detection, the computation of the area under the ROC curve (AUC) and k-nearest-neighbour (kNN) inference. However, sorting large arrays of high-precision values in MPC remains costly.

For example, the protocol of Asharov et al.~\cite{HeavyHitters} is optimized for 32-bit values in the prime field $\mathbb{Z}_{2^{61}-1}$, with replicated secret sharing among three parties and an honest majority. Supporting 64-bit values, which are common in machine learning (ML) frameworks, requires additional operations in this field, and replicated sharing does not match the 2-out-of-2 additive sharing used in many privacy-preserving ML (PPML) systems.

In this work, we present an efficient three-party sorting protocol for high-precision (64-bit) data. It works directly in the ring $\mathbb{Z}_{2^{64}}$ and is designed for the widely used 2-out-of-2 additive secret sharing model. It uses radix-sort techniques with native 64-bit arithmetic, so it avoids the modular arithmetic of prime fields. It also fits directly into PPML frameworks that use this sharing scheme, where sorting has been less explored. We also add an optional verification layer that gives correctness with abort: either the shared output is a correct sorting of the unmodified inputs, or the honest parties abort. This is not standard malicious security. Except with a small probability, a deviating party, a proxy or the helper, cannot make the honest parties accept a wrong output and learns at most one bit about the inputs per run, namely the result of the final check, and it can make the honest parties abort. We evaluate the protocol in three applications: heavy-hitters detection, AUC computation with ties (up to 5× faster than~\cite{ppAURORA}), and kNN inference. For sorting itself, our semi-honest protocol sorts 10M 32-bit elements 1.6× faster than the closest prior work~\cite{HeavyHitters}, which means about 39\% less time. For 64-bit inputs, the gap to the projected times of~\cite{HeavyHitters} is larger.

Our protocol follows the radix-sort and permutation-composition paradigm of~\cite{HeavyHitters}, but their primitives do not transfer to our setting. In replicated 3PC, each party holds overlapping shares, whereas our setting has two proxies holding $2$-out-of-$2$ additive shares and a helper that must assist without learning the data or the sorting permutation. One could convert the additive shares to replicated shares, run~\cite{HeavyHitters} and convert the result back. However, 64-bit values do not fit into its field $\mathbb{Z}_{2^{61}-1}$, and each conversion between $\mathbb{Z}_{2^{64}}$ and a prime field needs extra bit-level work. The helper would then also hold shares of the data, which our setting avoids. Even without the cost of these conversions, our measured times on large inputs are lower than those reported in~\cite{HeavyHitters}. Our contribution is therefore not the radix-sort template, but efficient conversion and permutation primitives for this helper-assisted additive setting.

The main difficulty in designing these primitives comes from the asymmetric roles of the parties. In replicated 3PC, each pair of parties shares a part of every value, so a pair can shuffle the data with a permutation that the third party does not know, and the roles can rotate. In our setting, only the two proxies hold the data. In our primitives, the helper works on values that the proxies have masked. Each such value must look uniformly random to the helper, and this must hold for all values that the helper sees during the whole sort, not only within one step. This leads to three problems. First, a shuffle does not hide a vector, because it keeps the multiset of the values. Our proxies also mask the values with a random vector and refresh their shares with shares of zero, so that each message is uniform on its own. Second, hiding a permutation is harder than hiding a vector. When two permutations are composed, the natural idea is to mask the first one with a random permutation and the second one with its inverse, so that the masks cancel. The helper then sees a conjugate of the sorting permutation, which has the same cycle structure. For example, if the cumulative permutation is the identity, the helper sees the identity permutation, whatever mask the proxies use. We use two independent permutation masks that cancel during the composition (Section~\ref{sec:composeperm}). Third, the helper creates the new permutation shares in each round, so it knows one of them, and the proxies must mask this share again in the next round. Another problem arises when one party deviates from the protocol. A deviating helper can add errors to its outputs, and what it sees in later steps could then reveal information about the sorting permutation. In the verified mode, we address this problem with checked random bits for $\BtoA$, a multiplexer with shuffled inputs and fresh masks in $\compperm$ (Section~\ref{sec:malicioussec}). Our contributions are:
\begin{enumerate}
\item \textbf{Sorting for 2-out-of-2 additive sharing with native 64-bit arithmetic:}
We give a radix-sort protocol for two data-holding proxies and an online helper that holds no input share. It works natively over $\mathbb{Z}_{2^{64}}$, so it avoids prime-field operations and fits PPML frameworks that already use additive sharing. We give the A2B/B2A conversion, bit-level permutation generation and permutation application for this setting. Their masks hide both the data and the sorting permutation from the helper.

\item \textbf{Private permutation composition across rounds:}
We show that the natural way to mask a composition leaks the cycle structure of the sorting permutation to the helper. Our composition uses two independent permutation masks that cancel, and the proxies also mask the share that the helper created in the previous round. We prove that the view of the helper over all rounds can be simulated (Section~\ref{sec:secanalysis}).

\item \textbf{Output integrity with one bit of leakage:}
We add an optional verification layer that checks the final output once in replicated sharing, using existing protocols that are secure against one malicious party. A check of the output alone does not protect the data during the sort, so the sort also uses checked random bits for $\BtoA$, a multiplexer with shuffled inputs and fresh masks in $\compperm$. Except with a small probability, a deviating party, a proxy or the helper, cannot make the honest parties accept a wrong output, and it learns at most one bit per run, the result of the final check. This is not full malicious security, and it is separate from the semi-honest core.

\item \textbf{Implementation and evaluation:}
We implement the protocol and evaluate it on up to ten million elements. For 32-bit inputs, our sort needs up to $39\%$ less time than~\cite{HeavyHitters}. We also show its benefit in heavy hitters, AUC computation with ties, and kNN inference, where sorting is a key step.
\end{enumerate}

\section{Related Work}\label{sec:relatedwork}
% \subsection{Secure Multi-Party Computation}\label{sec:relatedworkmpc}
Secure multi-party computation was introduced by Yao via garbled circuits \cite{Yao} and was expanded by Goldreich, Micali, and Wigderson \cite{gmw}. SPDZ improves the efficiency of MPC with precomputed correlated randomness \cite{damgaard2012multiparty}. Kamara et al. \cite{Kamara2011OutsourcingMC} proposed an outsourcing model, in which a server assists computation without accessing private inputs. This model has been adopted by later work \cite{secureml, securenn, mohassel2018aby3} and more recently by helper-assisted protocols such as Asterisk~\cite{asterisk}, which provides fast primitives with an assisting party, but does not provide a dedicated secure sorting protocol. MPC has been widely applied in PPML, data analysis, and real world applications \cite{secureml, securenn, mohassel2018aby3, patra2020blaze, byali2020flash, wagh2021falcon, malkhi2004fairplay,aby2}.

% This paper does not propose a new framework but utilizes an existing server-aided 3-party framework \cite{cecilia} and extends it by designing and implementing all necessary secure functions for privacy-preserving sorting. Given that our scope covers secure sorting implementation and its applications, and due to space limitations, this overview is necessarily brief; for a more comprehensive discussion, readers are referred to the cited works.

% \subsection{Secure Sorting}\label{sec:relatedworksorting}
% One of the first works in secure sorting is by Yao \cite{Yao}, who proposed an MPC protocol based on garbled circuits. This work laid the foundation for the development of many subsequent protocols and has been widely cited in the literature.

Early secure sorting used data-oblivious sorting networks. Batcher's networks~\cite{Bitonic} need $O(m \log^2 m)$ comparisons. Randomized Shellsort~\cite{Shell} needs $O(m\log m)$ comparisons but sorts correctly only with high probability. The AKS network~\cite{AKS} is asymptotically optimal, but its constants are too large in practice, and ZigZag sort~\cite{ZigZag} is hard to parallelize because of its large depth.

Sorting with homomorphic encryption needs no interaction, but homomorphic comparisons are costly and need a large multiplicative depth~\cite{cryptoeprint:2015/981, cryptoeprint:2015/995, Chatterjee2013AcceleratingSO}. Cetin et al.~\cite{hesortingselcan2021} reduced the multiplicative depth with a polynomial rank sort, and~\cite{hong2021efficient} combined HE with sorting networks for better scalability. Still, their running times are much higher than those of interactive MPC.

% The principles of homomorphic encryption allow sorting operations to be performed on encrypted data without decryption. This field has gained attention due to its potential for privacy-preserving computations in cloud environments. Many research \cite{cryptoeprint:2015/981, cryptoeprint:2015/995, Chatterjee2013AcceleratingSO} focused on adapting classical sorting algorithms to homomorphic encryption but faced scalability issues. Recently, \cite{hong2021efficient} integrated homomorphic encryption with a sorting network approach to address the scalability issue. Cetin et al. \cite{hesortingselcan2021} proposed another homomorphic solution and introduced the polynomial rank sort algorithm that presents theoretical improvements in multiplicative depth compared to similar algorithms. Although recent works indicate a shift towards more efficient homomorphic sorting methods, homomorphic sorting still confronts scalability and performance limitations compared to other cryptographic methods. 

Within MPC, comparison-based protocols include the quicksort design of~\cite{CompSort}, which first shuffles its input to hide the data-dependent access pattern. Araki et al.~\cite{SecureGraph} presented a secure three-party sorting protocol based on~\cite{CompSort}, which is one of the fastest quicksort solutions. However, quicksort is not stable, and the shuffle hides the access pattern only when all keys are distinct. Kei et al.~\cite{kei2026ssm} use this shuffle-then-sort approach in a two-party protocol for batch private interval lookups. After the shuffle, the comparison results and the sorting permutation of the shuffled list are public, so the parties can undo the sort locally. To hide how often a key repeats, they append a secondary key that makes all keys unique, which adds up to $2\times$ overhead. Our protocol takes a different route. It keeps the sorting permutation secret-shared, so the parties learn nothing about the order. Equal keys need no extra step, because radix sort is stable, and the shared permutation can be applied to other vectors, such as the labels in kNN, without a new sort. We do not compare with~\cite{kei2026ssm} in our experiments. Its protocol handles about 3,400 lookups per second on a LAN for a table with $2^{16}$ rows, so it sorts a few thousand items per second, while ours sorts about 250,000 64-bit items per second (Table~\ref{tab:sorttiming}). Part of this gap comes from the setting: it runs between two parties without a helper, on one thread. A stable and data-oblivious alternative is the secure radix sort of~\cite{Bogdanov}. It computes a sorting permutation bit by bit, from the least significant bit upward, and applies it to the data. Later work~\cite{HonestMajority} reduces communication by composing successive permutations instead of applying each of them to the full array. Asharov et al.~\cite{HeavyHitters} also use this composition technique. Sorting is a building block of many analytics tasks, such as private set intersection~\cite{Jnsson2011SecureMS, 10.1145/3133956.3134065, 10.1145/3338498.3358645}, deduplication~\cite{recordlink, HonestMajority}, heavy hitters~\cite{HeavyHitters}, outlier detection, kNN inference and AUC computation. More recent work studies related primitives in other settings. Song et al.~\cite{song2024shuffle} give a maliciously secure shuffle, which applies a random secret permutation instead of a data-dependent sorting permutation, and Agarwal et al.~\cite{agarwal2024fsssort} realize sorting and selection with function secret sharing. ORQ~\cite{orq} is a system for relational analytics under MPC with its own oblivious sorting, and its three-party mode uses replicated sharing. It compares its sort with SecretFlow, MP-SPDZ and its own reimplementation of~\cite{HeavyHitters}, whose code is not public. On its testbed (AWS c7a.16xlarge, up to 25\,Gbps), its times are not lower than those reported in~\cite{HeavyHitters}, for example about 5.5\,s against 2.26\,s for $2^{20}$ items with 32-bit keys, so we compare with~\cite{HeavyHitters}. Apart from SecretFlow-SCQL~\cite{scql}, these works do not address sorting with $2$-out-of-$2$ additive sharing. In SCQL, two data owners sort such shares with a trusted third party. Its radix sort follows~\cite{HonestMajority} and applies each permutation by shuffle-then-open: the third party receives the shuffle permutations of the parties to create the randomness, and the data owners see the shuffled permutations. Most of its optimizations need keys in plaintext or reveal intermediate sizes. Its fully oblivious GROUP-BY runs one sort per key and takes 182\,s for $10^6$ rows with two keys in LAN, so at most about 91\,s per sort, against 3.3\,s for our 64-bit sort on different hardware. Our proxies never open a permutation, and our helper sees only permutations masked with fresh random permutations. SCQL considers semi-honest parties only and gives informal security arguments.

We follow the radix-sort and permutation-composition approach of~\cite{Bogdanov, HonestMajority, HeavyHitters}, but we develop the primitives for a different sharing model and add a verification layer with a different guarantee.
The closest prior work~\cite{HeavyHitters} uses replicated sharing over a prime field for 32-bit values. Our construction works natively over $\mathbb{Z}_{2^{64}}$ with 2-out-of-2 additive secret sharing, so it can be integrated directly into existing PPML frameworks. We develop radix-sort primitives for this sharing model and extend the protocol with a verification layer that gives correctness with abort (output integrity). The layer checks the sorted output once in $2$-out-of-$3$ replicated sharing~\cite{araki2016}, with an order test and a multiset test. It verifies the AND gates with cut-and-choose on triples~\cite{araki2017} and the field multiplications with the check of~\cite{chida2018}. Against a deviating helper, our $\BtoA$ uses random bits in Boolean and arithmetic form, similar to the daBits of~\cite{rotaru2019marbled}, and the proxies check these bits before they use them.

\section{Preliminaries} \label{sec:preliminaries}

\subsection{Notation}\label{sec:notation}
The framework uses $2$-out-of-$2$ secret sharing in which $\ashare{a}{}{}{0}{}$ and $\ashare{a}{}{}{1}{}$ are two arithmetic shares of a $\numbit$-bit variable $a$ such that $\ashare{a}{}{}{0}{} + \ashare{a}{}{}{1}{} \mod{\ringA} = a$. In this work, $\ringA=2^{64}$, so the shares are elements of the ring $\ring$. The sort processes $\numbit$ bits per value, one in each radix round. We use $\numbit=64$ unless we state otherwise. Shares of permutation indices, including the outputs of $\BtoA$, use the smaller ring $\mathbb{Z}_{2^{w}}$ with $w=\lceil\log_2(\arrlen+1)\rceil$. The sorting algorithm uses arithmetic, Boolean, and permutation shares. Each type of sharing is indicated by a subscript letter: A for arithmetic, B for Boolean, and P for permutation. Table~\ref{tab:notations} summarizes the notations, and Section~\ref{sec:permutation} explains the permutation shares.

\begin{table}[t]
\footnotesize
\centering
\caption{Notation}
\label{tab:notations}
\begin{tabular}{cl}
\toprule
Symbol & Description \\
\midrule
$\ashare{\inp}{}{}{}{}$ & Arithmetic share of $\inp$ for $\party_i$:  $\inp= \ashare{\inp}{}{}{0}{} + \ashare{\inp}{}{}{1}{}$ \\
$\bshare{\inp}{}{}{}$ & Boolean share of $\inp$ for $\party_i$:  $\inp=\bshare{\inp}{}{}{0} \oplus \bshare{\inp}{}{}{1}$ \\
$\pshare{\inp}{}{}{}$ & Permutation share of $\inp$ for $\party_i$: $\inp= \pshare{\inp}{}{}{0} \circ \pshare{\inp}{}{}{1}$ \\
$\ashare{\inpvec}{j}{}{}{}$ & Arithmetic shares of the $j^{th}$ bits of all elements of $\inpvec$  \\
$\ashare{\inpvec}{}{}{}{j}$ & Share of the $j^{th}$ element $a_j$ of $\inpvec$ \\
$\circ$ & Permutation operation symbol \\
$\oplus$ & XOR operation \\
\bottomrule
\end{tabular}
\end{table}

% Boolean shares are denoted as  $\bshare{\inp}{}{}{0}$ and $\bshare{\inp}{}{}{1}$, and the XOR of these shares gives the original number $a$. 
 % Permutation shares (components) can be produced only when the original data is a permutation. In such cases, two permutations  $\pshare{\inpvec}{}{}{0}$ and $\pshare{\inpvec}{}{}{1}$ are created, and their composition, $\Vec{a} = \pshare{\inpvec}{}{}{0} \circ \pshare{\inpvec}{}{}{1}$, reconstructs the original array. The order of permutation shares matters when reconstructing the permutation. 

In sorting operations, the input is an array, unless otherwise specified. An element of an array $\vec{a}$ is denoted as $a_j$, where $j$ is the index of the element. Similarly, the $i^{th}$ arithmetic share of the array is written as $\asharevector{a}{}{}{i}{j}$, and $\asharevector{a}{k}{}{i}{j}$ is the share of $\party_i$ of the $k^{th}$ bit of $a_j$. We use $\asharevector{a}{k}{}{i}{}$ for the shares of the $k^{th}$ bits of all elements. The notation is the same for the other share types.

\subsection{Framework and Threat Model}\label{sec:threatmodel}
Our protocol runs in a three-party MPC framework based on $2$-out-of-$2$ additive secret sharing~\cite{cecilia}, which supplies standard primitives (multiplexer, multiplication, $64$/$128$-bit operations). Section~\ref{sec:Method} gives the $\AtoB$ and $\BtoA$ conversions that our protocol needs. We consider three parties in an honest-majority setting with at most one corrupted party. The two proxies $\party_0,\party_1$ hold additive shares of the input vector $\inpvec\in(\ring)^{\arrlen}$ ($\arrlen$ elements), and $\helper$ ($\party_2$) assists. The parties are connected by private and authenticated channels. Messages have a fixed length, and a party aborts on a missing or malformed one.

\paragraph{Preprocessing and randomness.}
Every mask opened to the $\helper$, in particular the common random value $\crn$ used in $\AtoB$, is generated independently of the $\helper$. In our implementation, $\party_0$ and $\party_1$ derive it from the seed of a pseudorandom generator (PRG) that they share, so both proxies know it and the $\helper$ does not. The $\helper$ never generates such a mask, because otherwise the masked value sent to it would reveal the input. Beaver triples and other correlations follow the distribution specified by each primitive. In the verified mode of Section~\ref{sec:malicioussec}, the $\helper$ also generates and distributes shares of random bits for $\BtoA$. These bits never mask a value that the $\helper$ sees, and the proxies check them first.

\paragraph{Security goals.}
We separate the two regimes the protocol targets.

\emph{Semi-honest.} When all parties follow the protocol, it realizes the standard ideal sorting functionality $\func{\app}$: on input additive shares of $\inpvec\in(\ring)^{\arrlen}$ from the two proxies, $\func{\app}$ reconstructs $\inpvec$, computes the stable ascending sort $\vec{b}=\mathrm{sort}(\inpvec)$, and returns fresh additive shares of $\vec{b}$, one to each proxy. Ascending means the order of the values as unsigned integers in $[0,2^{64})$. For signed values in two's complement, such as fixed-point numbers, the proxies can flip the most significant bit of the Boolean shares before $\gensortperm$. Only one proxy flips its share, so this step is local, and the permutation then follows the signed order. The protocol provides both privacy and correctness against one corrupted party: each primitive realizes its ideal functionality and their composition realizes $\func{\app}$, with proofs in Section~\ref{sec:secanalysis}.

\emph{Active deviation.} The parties sort, then run the verification layer of Section~\ref{sec:malicioussec}, and release the output only if the check passes. In this mode, the data owners give their inputs in replicated form. The layer provides \emph{correctness with abort}: honest parties never accept an output that is not a sorted permutation of the input of the data owners (equal keys may appear in any order), except with the small probability bounded in Theorem~\ref{thm:integrity}. We do \emph{not} claim full privacy against an active adversary. A deviating party, a proxy or the $\helper$, can change the order during the sort, and the check catches this only when the result is not sorted. As a result, the check can reveal one bit about the inputs. This bit can answer any yes/no question about the inputs that the deviating party chooses, for example whether two items are equal. Apart from this bit, the deviating party learns nothing about the inputs. For the $\helper$, this holds except with probability at most $2^{-40}$. Functionality~\ref{func:vsort} in Section~\ref{sec:malicioussec} states this guarantee formally.

\paragraph{Trust assumptions in practice.}
We assume that at most one of the three parties is corrupted. In practice, different organizations with no reason to share their views should run them. For example, two institutions that analyze their joint data can run the proxies, and an independent operator, such as a research infrastructure or a cloud provider, can run the $\helper$. This is the same non-collusion assumption as in other outsourced and helper-assisted MPC systems~\cite{Kamara2011OutsourcingMC, secureml, mohassel2018aby3, asterisk}. The $\helper$ never receives data from the data owners, and in the verified mode it receives only seeds from them. Contracts, audits and separate administrative domains can support the assumption. If two parties collude, they can reconstruct the data. The semi-honest mode fits settings where the operators are audited and have strong reasons to follow the protocol. The verified mode removes the need to trust that each party follows the protocol, at the price of one bit of leakage.

%  \begin{figure}
%     \centering        
%     \includegraphics[width=0.5\columnwidth]{cecilia-new-horizontal.pdf}
%     \caption{Illustration of the framework and secret sharing}
%     \label{fig:CECILIA_structure}
% \end{figure}

\subsection{Permutation}\label{sec:permutation}
Formally, a permutation is a bijection from a finite set to itself. We use the set $\{1, 2, \dots, m\}$. Applying a permutation $\permG$ to an array $\inpvec$ rearranges the array: $\permG(i)$ is the index in the original array of the element that moves to position $i$. For example, if $\permG = (1, 4, 2, 3)$ and the input is $\inpvec = (21, 42, 3, 74)$, then the permuted array is: 
\begin{multline*}
(\inpvec[\permG(1)],\inpvec[\permG(2)],\inpvec[\permG(3)],\inpvec[\permG(4)]) \\
= (\inpvec[1],\inpvec[4],\inpvec[2],\inpvec[3]) = (21,74,42,3)
\end{multline*}
%It results in $\{21,74,42,3\}$.

The inverse permutation $\permG^{-1}$ maps each original index to its new position. We write $\perm{\permG}{\inpvec}$ for the array with $(\perm{\permG}{\inpvec})_i=a_{\permG(i)}$. A permutation is itself an array of indices, so $\perm{\permG}{\permC}$ is defined in the same way and is again a permutation. We use this to create permutation shares. In the sort, $\permC$ and $\permG$ map each element to its position in the sorted array. We call them inverse sorting permutations, since the sorted array is $\perm{\permG^{-1}}{\inpvec}$. 
% For example, for a permutation $\vec{\pi} = (2, 3, 1)$, we define permutation shares such that $\vec{\pi}(x) = \langle\vec{\pi}\rangle_{P_0}(\langle\vec{\pi}\rangle_{P_1}(x))$, i.e. the permutation $\vec{\pi}$ is the composition $\langle\vec{\pi}\rangle_{P_0} \circ \langle\vec{\pi}\rangle_{P_1}$.
% Suppose $P_1$ and $P_0$ hold their shares respectively:

% \noindent$\langle\vec{\pi}\rangle_{P_1} = (1, 3, 2)$, meaning $\langle\vec{\pi}\rangle_{P_1}(1) = 1$, $\langle\vec{\pi}\rangle_{P_1}(2) = 3$, $\langle\vec{\pi}\rangle_{P_1}(3) = 2$.

% \noindent$\langle\vec{\pi}\rangle_{P_0} = (2, 1, 3)$, meaning $\langle\vec{\pi}\rangle_{P_0}(1) = 2$, $\langle\vec{\pi}\rangle_{P_0}(2) = 1$, $\langle\vec{\pi}\rangle_{P_0}(3) = 3$.

% To reconstruct the full permutation $\vec{\pi}$, compute:
% \begin{itemize}
%     \item $\vec{\pi}(1) = \langle\vec{\pi}\rangle_{P_0}(\langle\vec{\pi}\rangle_{P_1}(1)) = \langle\vec{\pi}\rangle_{P_0}(1) = 2$
%     \item $\vec{\pi}(2) = \langle\vec{\pi}\rangle_{P_0}(\langle\vec{\pi}\rangle_{P_1}(2)) = \langle\vec{\pi}\rangle_{P_0}(3) = 3$
%     \item $\vec{\pi}(3) = \langle\vec{\pi}\rangle_{P_0}(\langle\vec{\pi}\rangle_{P_1}(3)) = \langle\vec{\pi}\rangle_{P_0}(2) = 1$
% \end{itemize}

% Thus, the reconstructed permutation is $\vec{\pi} = (2, 3, 1)$, matching the original.

\section{Methodology} \label{sec:Method}
\begin{figure}[t]
    \centering    
    \includegraphics[width=0.75\linewidth]{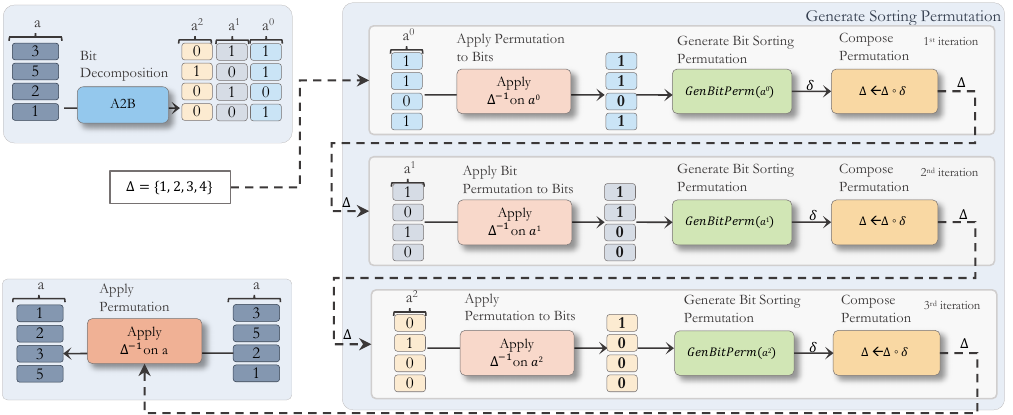}
    \caption{Radix sort on four 3-bit numbers: bit decomposition, per-bit permutation generation, composition into sorting permutations, and final permutation to sort the array. Plain data shown for clarity.}
    \label{fig:sorting}
\end{figure}

Radix sort processes the elements bit by bit, from least to most significant. After the final pass the array is fully sorted. In an MPC setting the bits cannot be inspected directly, so, following prior oblivious-sort designs~\cite{Bogdanov,HeavyHitters}, we instead securely compute a sorting permutation and apply it to the data. Our protocol builds on this approach but realizes it in the 2-out-of-2 additive setting with a helper. Figure~\ref{fig:sorting} illustrates the process on four 3-bit values.

% Radix Sort works by sorting the elements based on each digit or index, from the least significant to the most significant. At each stage, the items in the array are ordered based on the current bit's value, ensuring that the entire list is sorted after the final pass. In the context of MPC, privacy constraints prevent direct observation and sorting of these bits. As addressed in prior works \cite{Bogdanov, HeavyHitters}, the solution is to securely compute and apply a sorting permutation to the data. Our protocol builds on this oblivious radix sort approach, but we realize the algorithm in a different setup and significantly improve both communication and computation costs.

% We first present an overview of our radix sort method in Section \ref{sec:radix-sort}, detailing how we accommodate the sorting generation \cite{Bogdanov} and permutation composition methods \cite{HonestMajority,HeavyHitters}. The following sections provide step-by-step implementation details: computing the inverse sorting permutation, applying the permutation in MPC, and composing permutations. Finally, we describe the overall sorting protocol, which integrates these previously explained methods and building blocks.

\subsection{Overview of Radix Sort Protocol}\label{sec:radix-sort}
Our protocol operates on arithmetic shares of the inputs. To perform radix sort in MPC, our protocol first converts arithmetic shares into bit shares and then computes an oblivious sorting permutation building on~\cite{Bogdanov} for per-bit permutation generation and the permutation-composition method of~\cite{HonestMajority, HeavyHitters}. The steps:

% Radix sort operates on the binary representation of numbers, processing bits from least to most significant. In an MPC setting, privacy constraints prevent direct observation of these bits. To address this, our protocol, which operates on arithmetic shares of the data, decomposes arithmetic shares into bits shares. Then, we securely compute and apply oblivious sorting permutation. We build on the foundational work of Bogdanov et al. \cite{Bogdanov} for permutation generation and the efficient permutation composition method from \cite{HonestMajority} and \cite{HeavyHitters}. This work implements these techniques within our distinct 2-out-of-2 additive sharing setup with new components to improve communication and computation costs. The steps involved in our method are:

% Bogdanov et al. \cite{Bogdanov} apply this inverse sorting permutation to all bits, which incurs a significant cost. In contrast, the approaches in \cite{HeavyHitters} and \cite{HonestMajority} overcome this overhead by composing permutations. Rather than applying the permutation to all bits, it is applied only to the next one. A sorting permutation for that bit is then generated and composed with the previous one. This method allows for the cumulative computation of a sorting permutation. This work also benefits from the \textit{permutation composition} approach. We implemented our method in a different setup with new components to improve communication and computation cost. The steps involved in our method are:
\begin{enumerate}
    \item \textbf{Bit Decomposition:} Each number in the input array is decomposed into its individual binary digits so that the sort can process the bits one by one.
    \item \textbf{Iterative Permutation Generation:} Processing bits from the least significant bit (LSB) to the most significant bit (MSB), a stable inverse sorting permutation is computed for the current bit, capturing the rearrangement needed to preserve the order established by previous bits.
    \item \textbf{Permutation Composition and Application:} Rather than re-applying a permutation to the whole array, the new per-bit permutation is composed with the cumulative permutation from prior bits, and the result is applied only to the next bit's shares \cite{HeavyHitters}.
    \item \textbf{Final Sorting:} After all bits are processed, the cumulative permutation is the stable inverse sorting permutation of the array. Applying its inverse sorts the input.

\end{enumerate}

\subsection{Bit Decomposition}

Since the inputs are arithmetically shared, they must be converted to Boolean shares for the bitwise sort, and back again where needed. We use two conversion protocols: Arithmetic to Boolean ($\AtoB$) and Boolean to Arithmetic ($\BtoA$). For clarity, we explain them on a single value, but both work on vectors. 

\paragraph{Arithmetic To Boolean Share Conversion (A2B)} \label{sec:A2B}  
% As outlined in Algorithm \ref{alg:A2B}, i
Initially, the proxies hold the arithmetic shares of the input $\inp$ and a common random number $\crn$. Each proxy first adds its input share to its random share, $\ashare{\inp}{}{}{i}{} + \ashare{\crn}{}{}{i}{}$, and sends the result to the $\helper$. Since $\crn$ masks $\inp$, the reconstructed value $\inp + \crn$ appears random to $\helper$. The $\helper$ then creates Boolean shares of the reconstructed value and sends each share $\bshare{\inp + \crn}{}{}{i}$ to the corresponding $\party_i$. Finally, each proxy removes the mask by subtracting the Boolean shares of $\crn$, yielding Boolean shares of the original input $\inp$. Appendix \ref{appx:Booleansub} provides further details on the Boolean subtraction operation, adapted from the method in \cite{aby2} for our 3-party setting.

% \begin{algorithm}[t]
% \footnotesize
%     \DontPrintSemicolon
%     \SetKwInOut{Input}{input}
%     \SetKwInOut{Output}{output}
%     \SetKwInOut{Common}{commons}
%     \SetKwFunction{Protocol}{$\AtoB$}
%     \SetKwProg{myalg}{Algorithm}{}{}
    
%     \myalg{\Protocol{}}{
%         \Input{$\party_i$ holds the secret share $\ashare{\inp}{}{}{i}{}$ for $i\in\{0,1\}$}
%         \Output{$\party_i$ holds the secret share $\bshare{\inp}{}{}{i}{}$ for $i \in \{0,1\}$}
%         \Common{$\party_0$ and $\party_1$ hold a common random number $\crn$ and its shares}

%         $\party_i$ sends $\ashare{\inp}{}{}{i}{} + \ashare{\crn}{}{}{i}{}$ to $\helper$ for each $i \in \{0,1\}$\;
     
%         $\Helper$ executes the lines $4-7$\;
%         Receive $\ashare{\inp}{}{}{i}{} + \ashare{\crn}{}{}{i}{}$ from proxies\;
%         $a+r \gets \ashare{\inp}{}{}{0}{} + \ashare{\crn}{}{}{0}{} + \ashare{\inp}{}{}{1}{} + \ashare{\crn}{}{}{1}{}$\;
%         Create and send Boolean shares of $(\inp+\crn)$ to $\party_i$ for $i \in \{0,1\}$\;
        
%         $\party_{0}$ and $\party_{1}$ executes the lines $8-9$\;
%         Receive $\bshare{\inp+\crn}{}{}{i}$ from $\helper$\;
%         $\bshare{\inp}{}{}{i} \gets \boolsub(\bshare{\inp+\crn}{}{}{i}$, $\bshare{\crn}{}{}{i})$
%     }
%     \caption{Arithmetic to Boolean Share}
%     \label{alg:A2B}
% \end{algorithm}

\paragraph{Boolean to Arithmetic Share Conversion} \label{sec:B2A}
Algorithm~\ref{alg:B2A} converts Boolean shares of a bit into arithmetic shares. $\party_0$ and $\party_1$ hold the shares $\bshare{\inp}{k}{}{i}$ of the input bit and Boolean shares $\bshare{\crb}{}{}{i}$ of a random bit $\crb$ that both of them know. Each proxy XORs its bit share with its share of $\crb$ and sends the result to the $\helper$. The $\helper$ reconstructs $\inp^k\oplus\crb$, which is a uniform bit in its view, so it cannot tell $\inp^k$ from its complement. It computes the complement and creates arithmetic shares of both values. The proxies know $\crb$, so they pick the shares of the correct value. To reduce communication, the $\helper$ derives $\ashare{z[0]}{}{}{0}{}$ and $\ashare{z[1]}{}{}{1}{}$ from random seeds that it shares with $\party_0$ and $\party_1$, respectively. Then it sends only one share per value instead of two, which halves the communication. The verified mode of Section~\ref{sec:malicioussec} replaces this step with a $\BtoA$ in which the $\helper$ does not take part online.

\begin{algorithm}[t]
    \LinesNumbered
    \footnotesize
    \DontPrintSemicolon
    \SetKwInOut{Input}{input}
    \SetKwInOut{Output}{output}
    \SetKwInOut{Common}{commons}
    \SetKwFunction{Protocol}{$\BtoA$}
    \SetKwProg{myalg}{Algorithm}{}{}
    \myalg{\Protocol{}}{
        \Input{$\party_0$ and $\party_1$ hold data shares $\bshare{\inp}{k}{}{0}$, $\bshare{\inp}{k}{}{1}$}
        \Output{Arithmetic shares $\ashare{\inp}{k}{}{i}{}$ in $\mathbb{Z}_{2^w}$}
        \Common{$\party_0$ and $\party_1$ know a common random bit $\crb$ and hold its shares $\bshare{\crb}{}{}{i}$}
        $\party_i$ sends $\xor{\bshare{\crb}{}{}{i}}{\bshare{\inp}{k}{}{i}}$ to $\helper$ for $i \in \{0,1\}$\;
        %$\party_1$ sends $\bshare{\inp}{k}{}{1}$ to $\helper$\;
        
        $\Helper$ executes the lines $3-6$\;
        Receive $\xor{\bshare{\crb}{}{}{i}}{\bshare{\inp}{k}{}{i}}$ from $\party_i$\;
        $z[0] \gets \xor{\xor{\bshare{\crb}{}{}{0}}{\bshare{\crb}{}{}{1}}}{\xor{\bshare{\inp}{k}{}{0}}{\bshare{\inp}{k}{}{1}}}$\;
        $z[1] \gets \overline{z[0]}$ \Comment{complement of z[0]}\;
        Create and send arithmetic shares $\ashare{z[0]}{}{}{i}{}$, $\ashare{z[1]}{}{}{i}{}$ to $\party_i$ for $i \in \{0,1\}$\;
        $\party_0$ and $\party_1$ receive the shares from $\helper$ and pick the correct share using $\crb$\;
        % $\party_0$ and $\party_1$ pick the correct share using $\crb$\;
    }
    \caption{Boolean to Arithmetic}
    \label{alg:B2A}
\end{algorithm}
 
\subsection{Generating the Sorting Permutation for Bits}\label{sec:GenBitPerm}
In each step of radix sort, we compute a stable, inverse sorting permutation, denoted as $\permC$. Algorithm~\ref{alg:genSortPerm} computes such a permutation, which maps each input element to its destination index for sorting by the current bit. For example, given the bit array $\Vec{x} = (1, 0, 1, 0, 0)$, the algorithm outputs $\permC = (4, 1, 5, 2, 3)$. Applying its inverse yields the sorted array $\Vec{x'} = \perm{\permC^{-1}}{\Vec{x}} = (0, 0, 0, 1, 1)$.

\begin{algorithm}[t]
    \LinesNumbered
    \footnotesize
    \DontPrintSemicolon
    \SetKwInOut{Input}{input}
    \SetKwInOut{Output}{output}
    \SetKwFunction{algo}{$\genperm$}
    \SetKwProg{myalg}{Algorithm}{}{}
    \myalg{\algo{}}{
    \Input{$\party_i$ holds arithmetic shares $\asharevector{\inp}{k}{}{i}{}$ of the $k$-th bits}
    \Output{$\party_i$ holds $\ashare{\permC}{}{}{i}{}$ for $i \in \{0,1\}$}
    For $i \in \{0,1\}$ $\party_i$ executes the following lines.\;
    \For{$1 \le j \leq \arrlen$}{
        $\ashare{f}{}{}{i}{j} \gets (1-i)- \ashare{\inp}{k}{}{i}{j}$ \Comment{only $\party_0$ adds $1$}\; 
        $\ashare{f}{}{}{i}{j+\arrlen} \gets {\ashare{\inp}{k}{}{i}{j}}$\;    
    }
    $\ashare{s}{}{}{i}{1} \gets \ashare{f}{}{}{i}{1}$\;
    \For{$2 \le j \le 2\cdot\arrlen$}{
        $\ashare{s}{}{}{i}{j} \gets \ashare{s}{}{}{i}{j-1} + \ashare{f}{}{}{i}{j}$\;     
    }
    $\ashare{\permC}{}{}{i}{}\gets\mux(\asharevector{s}{}{}{i}{1:m}, \asharevector{s}{}{}{i}{m+1:2m}, \asharevector{\inp}{k}{}{i}{})$\;
    }
    \caption{Generate Bit Sorting Permutation}
    \label{alg:genSortPerm}
\end{algorithm}

The algorithm finds the destination of each element in three steps. First, each proxy builds its share of a vector $\Vec{f}$ of length $2\arrlen$. The first $\arrlen$ entries mark the elements whose bit is 0, and the last $\arrlen$ entries mark the elements whose bit is 1. In line~3, only $\party_0$ adds the constant $1$, so the two shares add up to $1$ minus the bit. Second, each proxy computes the prefix sum of its share of $\Vec{f}$. The prefix sum is linear, so this step is local and needs no communication. The result is a vector $\Vec{s}$. For each position $j$, the first half of $\Vec{s}$ gives the number of zeros up to position $j$, which is the destination of the element at position $j$ if its bit is 0. The second half gives the number of all zeros plus the number of ones up to position $j$, which is the destination if the bit is 1. Finally, a multiplexer selects, for each position $j$, the entry of the first or the second half based on the bit of element $j$. The result is the permutation $\permC$.
%If the bit is $0$ it selects the value from the first half of $\Vec{s}$ at index $i$; otherwise from the second half. 
% This operation securely generates the final permutation $\permC$.

\subsection{Applying Permutation Over Bits}\label{sec:applybitperm}
Each radix round must keep the order established by the previous rounds. We therefore apply the inverse of the cumulative permutation $\permG$ to the current bit array before we generate the permutation for this bit. Algorithm~\ref{alg:applyperm} gives our protocol for this step.

%We use $\permG$ to denote this cumulative sorting permutation representing the overall permutation generated from processing all bits up to the previous iteration.

\begin{algorithm}[t]
    \LinesNumbered
    \footnotesize
    \DontPrintSemicolon
    \SetKwInOut{Input}{input}
    \SetKwInOut{Output}{output}
    \SetKwInOut{Common}{commons}
    \SetKwFunction{Protocol}{$\applyperm$}
    \SetKwProg{myalg}{Algorithm}{}{}
    
    \myalg{\Protocol{}}{
        \Input{$\party_i$ holds $\pshare{\permG}{}{}{i}$ and bit shares $\bsharevector{\inp}{k}{}{i}$ for $i\in\{0,1\}$}
        \Output{$\party_0$ and $\party_1$ hold the shares of sorted bits $\sortedbits$}
        \Common{$\party_0$ and $\party_1$ hold fresh common permutations $\comPerm$, $\vec\eta$, $\vec\psi$ and $\bsharevector{u}{}{}{i}$ s.t. $u=0$}

        $\party_0$ executes the lines 2-5\;
        Generate a random bit vector $\rb$\;
        Send $\perm{\pshare{\permG}{}{{-1}}{0}}{\rb}$ to $\party_1$\;
        
        $\bsharevector{\inp'}{k}{}{0} \gets \xor{\bsharevector{\inp}{k}{}{0}}{\rb} \oplus \bsharevector{u}{k}{}{0}$ \;
        
        Send $\pshare{\permG'}{}{}{0}=\perm{\comPerm}{\perm{\pshare{\permG}{}{}{0}}{\vec\eta}}$ and $\perm{\comPerm}{\bsharevector{\inp'}{k}{}{0}}$ to $\helper$\;
        
        $\party_1$ executes the lines 7-9\;
        Receive $\perm{\pshare{\permG}{}{{-1}}{0}}{\rb}$\;
        $\perm{\permG^{-1}}{\rb} \gets \perm{\pshare{\permG}{}{{-1}}{1}}{\perm{\pshare{\permG}{}{{-1}}{0}}{\rb}}$\;
        Send $\pshare{\permG'}{}{}{1}=\perm{\perm{\vec\eta^{-1}}{\pshare{\permG}{}{}{1}}}{\vec\psi}$ and $\perm{\comPerm}{(\bsharevector{\inp}{k}{}{1}\oplus\bsharevector{u}{k}{}{1})}$ to $\helper$\;
        
        $\Helper$ executes the lines $11-15$\;
        Get $\pshare{\permG'}{}{}{0}$, 
        $\perm{\comPerm}{\bsharevector{\inp'}{k}{}{0}}$, $\pshare{\permG'}{}{}{1}$, 
        $\perm{\comPerm}{(\bsharevector{\inp}{k}{}{1}\oplus\bsharevector{u}{k}{}{1})}$\;
        $\permG' \gets \perm{\pshare{\permG'}{}{}{0}}{\pshare{\permG'}{}{}{1}} = \perm{\perm{\comPerm}{\permG}}{\vec\psi}$, kept for $\compperm$\;
        
        $\perm{\comPerm}{\inp'} \gets \xor{(\perm{\comPerm}{\bsharevector{\inp'}{k}{}{0}})}{(\perm{\comPerm}{(\bsharevector{\inp}{k}{}{1}\oplus\bsharevector{u}{k}{}{1})})}$\;
        $\sortedbits' \gets \perm{(\permG')^{-1}}{\perm{\comPerm}{\inp'}}$\;
        Create and send Boolean shares of $\sortedbits'$ to $\party_i$\;
        $\party_0$ and  $\party_1$ receive $\bshare{\sortedbits'}{}{}{i}$\;
        $\party_0$: $\bshare{\sortedbits}{}{}{0} \gets \perm{\vec\psi}{\bshare{\sortedbits'}{}{}{0}}$\;
        $\party_1$: $\bshare{\sortedbits}{}{}{1} \gets \xor{\perm{\vec\psi}{\bshare{\sortedbits'}{}{}{1}}}{(\perm{\permG^{-1}}{\rb})}$\;
        }
    \caption{Apply permutation over bits}
    \label{alg:applyperm}
\end{algorithm}

The proxies use the $\helper$ to apply the inverse of $\permG$ to the bits, while both $\permG$ and the bits stay hidden from it. First, the proxies mask their bit shares $\bsharevector{\inp}{k}{}{i}$ and their permutation shares $\pshare{\permG}{}{}{i}$. $\party_0$ generates a random bit vector $\rb$, XORs it into its bit shares, and sends $\perm{\pshare{\permG}{}{{-1}}{0}}{\rb}$ to $\party_1$. $\party_1$ applies its own share to this vector and gets $\perm{\permG^{-1}}{\rb}$, which it uses later to remove the mask. Both proxies also XOR a fresh share of zero into their bit shares, and they shuffle the masked bits with a fresh common random permutation $\comPerm$ before they send them to the $\helper$. The proxies also mask their permutation shares with fresh common permutations: $\party_0$ sends $\perm{\comPerm}{\perm{\pshare{\permG}{}{}{0}}{\vec\eta}}$ and $\party_1$ sends $\perm{\perm{\vec\eta^{-1}}{\pshare{\permG}{}{}{1}}}{\vec\psi}$. Here $\vec\eta$ cancels. It is needed because the $\helper$ created the share of $\party_1$ in the previous $\compperm$ and knows it. The $\helper$ reconstructs $\permG'=\perm{\perm{\comPerm}{\permG}}{\vec\psi}$, which is uniform in its view. It uses $\permG'$ for the bits and keeps it for $\compperm$ in the same round, so the proxies do not send masked permutation shares again. Since $\permG'$ also contains $\vec\psi$, the result is permuted with $\vec\psi^{-1}$, and the proxies apply $\vec\psi$ to their shares.
%Radix sort requires the application of sorting permutation $\permG$ over the subsequent bits repetitively. Algorithm \ref{alg:applyperm} explains the protocol for permuting the bit shares $\bsharevector{\inp}{k}{}{i}$ using the shares of this cumulative sorting permutation $\pshare{\permG}{}{}{i}$. Proxies utilize $\helper$ to construct $\permG$ and apply the inverse of it to the bits. To prevent information leakage, proxies mask both $\bsharevector{\inp}{k}{}{i}$ and $\pshare{\permG}{}{}{i}$ ensuring $\helper$ cannot reconstruct the true values while permuting the bits. Algorithm \ref{alg:applyperm} summarizes the protocol described.  

%First, $\party_0$ generates a random bit vector $\rb$, then computes and sends $\perm{\pshare{\permG}{}{{-1}}{0}}{\rb}$ to $\party_1$ who will later remove $\rb$ from the permuted bits. Then, $\party_0$ masks its shares using a bitwise XOR with $\rb$ and the Boolean share of bit $0$ to obtain $\bsharevector{\inp'}{k}{}{0}$. Finally, it permutes $\bsharevector{\inp'}{k}{}{0}$ and $\pshare{\permG}{}{}{0}$ with $\comPerm$ before sending them to $\helper$.

%Similarly, $\party_1$ shuffles its own bit shares, $\bsharevector{\inp}{k}{}{1}$, using $\comPerm$. Unlike $\party_0$, $\party_1$ does not need to perform an XOR with a random bit vector, but it still masks its shares by XORing them with a Boolean share of 0. It then shuffles its share $\pshare{\permG}{}{}{1}$ using the 'inverse' of $\comPerm$ ensuring that $\permG$ remains consistent during reconstruction in the $\helper$. 

Next, the $\helper$ reconstructs the masked and shuffled bit array $\perm{\comPerm}{\inp'}$ and the masked permutation $\permG'$. It applies $(\permG')^{-1}$ to the bit array, which removes $\comPerm$, and sends fresh shares of the result to the proxies. The proxies apply $\vec\psi$ to their shares. Finally, $\party_1$ XORs $\perm{\permG^{-1}}{\rb}$ into its share and removes the mask $\rb$. In the end, both proxies hold shares of the permuted bits.
%,  proceeding to reconstruct $\perm{\comPerm}{\inp'}$ and $\perm{\comPerm}{\permG}$. Then it applies the inverse of $\perm{\comPerm}{\permG}$ to $\perm{\comPerm}{\inp'}$, achieving the desired permutation on the masked bits. Finally, the $\helper$ calculates and sends the Boolean shares of this result back to the proxies. Since $\party_1$ possesses the $\perm{\permG^{-1}}{\rb}$, sorted random masking bits, it can XOR this sequence with its received share to remove the mask from the shares. In the end, both proxies have the shares of the permuted bits.

\subsection{Composing Permutations} \label{sec:composeperm}
Algorithm~\ref{alg:composeperm} composes two shared permutations $\permG$ and $\permC$. It uses the masks of $\applyperm$ of the same round and gives the proxies shares of $\perm{\permG}{\permC}$, without revealing the permutations to the $\helper$.

\begin{algorithm}[t]
    \LinesNumbered
    \footnotesize
    \DontPrintSemicolon
    \SetKwInOut{Input}{input}
    \SetKwInOut{Output}{output}
    \SetKwInOut{Common}{commons}
    \SetKwFunction{Protocol}{$\compperm$}
    \SetKwProg{myalg}{Algorithm}{}{}
    \myalg{\Protocol{}}{
        \Input{$\party_i$ holds $\pshare{\permG}{}{}{i}$ and $\ashare{\permC}{}{}{i}{}$ for $i\in\{0,1\}$, and $\helper$ holds $\permG'=\perm{\perm{\comPerm}{\permG}}{\vec\psi}$ from $\applyperm$}
        \Output{Permutation components of $\permG_{new} =(\perm{\permG}{\permC})$}
        \Common{$\party_0$ and $\party_1$ hold $\comPerm$ and $\vec\psi$ of $\applyperm$ in the same round and a fresh common random vector $\vec\zeta$}
        
        $\party_0$ calculates $\ashare{\permC'}{}{}{0}{} \gets \perm{\vec\psi^{-1}}{\ashare{\permC}{}{}{0}{}} + \vec\zeta$\;
        $\party_1$ calculates $\ashare{\permC'}{}{}{1}{} \gets \perm{\vec\psi^{-1}}{\ashare{\permC}{}{}{1}{}} - \vec\zeta$\;
        $\party_i$ sends $\ashare{\permC'}{}{}{i}{}$ to $\helper$ for $i \in \{0,1\}$\;
        
        $\Helper$ executes lines $5-7$\;
        $\permC' \gets \ashare{\permC'}{}{}{0}{} + \ashare{\permC'}{}{}{1}{} = \perm{\vec\psi^{-1}}{\permC}$\;
        $\perm{\comPerm}{(\perm{\permG}{\permC})} \gets \perm{\permG'}{\permC'}$\;
        Create and send permutation shares of $\perm{\comPerm}{(\perm{\permG}{\permC})}$ to proxies\;
        $\party_0$: $\pshare{\permG_{new}}{}{}{0} \gets \perm{\comPerm^{-1}}{\pshare{\perm{\comPerm}{(\perm{\permG}{\permC})}}{}{}{0}}$\;
        $\party_1$: $\pshare{\permG_{new}}{}{}{1} \gets \pshare{\perm{\comPerm}{(\perm{\permG}{\permC})}}{}{}{1}$\;
    }
    \caption{Compose Permutations}
    \label{alg:composeperm}
\end{algorithm}

The proxies have the arithmetic shares of $\permC$, and the $\helper$ already holds $\permG'=\perm{\perm{\comPerm}{\permG}}{\vec\psi}$ from $\applyperm$ in the same round. The proxies therefore only send their shares of $\permC$, permuted with $\vec\psi^{-1}$ and re-randomized with a fresh share of zero ($+\vec\zeta$ and $-\vec\zeta$). Without the share of zero, the $\helper$ would see the multiset of the values of each share, since a permutation only moves the values. In the first round of $\gensortperm$ there is no $\applyperm$, so there the proxies only send their masked permutation shares, as in $\applyperm$.

The $\helper$ reconstructs $\permC'=\perm{\vec\psi^{-1}}{\permC}$. When it composes $\permG'$ and $\permC'$, $\vec\psi$ cancels and it gets $\perm{\comPerm}{(\perm{\permG}{\permC})}$, which is still masked by $\comPerm$. Finally, the $\helper$ creates new shares of this permutation and sends them to the proxies, and $\party_0$ removes $\comPerm$ from its share. Both proxies now hold the shares of $\perm{\permG}{\permC}$.

The masks $\comPerm$ and $\vec\psi$ must be independent. If the proxies used $\comPerm$ on one side and $\comPerm^{-1}$ on the other side, the $\helper$ would reconstruct $\perm{\perm{\comPerm}{\permG}}{\comPerm^{-1}}$. This is a conjugate of $\permG$, and it has the same cycle structure as $\permG$. For example, it has the same number of fixed points. With independent masks, $\permG'$ and $\permC'$ are uniform and independent in the view of the $\helper$ (Theorem~\ref{thm:compperm}). Reusing the masks of $\applyperm$ also reduces communication, since each proxy sends one vector in $\compperm$ instead of two. In the verified mode, $\compperm$ uses fresh masks instead (Section~\ref{sec:malicioussec}).
%The composition of these reconstructed values results in $\perm{\perm{\comPerm}{\permG}}{\permC}$ since composing $\comPerm$ with inverse gives the identity permutation which has no effect. Note that $\perm{\permG}{\permC}$ is the composition we want to achieve. Importantly, since it is permuted by $\comPerm$, which is unknown to the $\helper$, it cannot deduce the resultant composed permutation. Finally, $\helper$ creates permutation shares $\pshare{\perm{\perm{\comPerm}{\permG}}{\permC}}{}{}{i}$ and sends them to parties. After that, $\party_0$ applies one more permutation operation to revert the effect of $\comPerm$ from the shares.  

\subsection{Generate Sorting Permutation}
This section gives the full protocol for generating the stable inverse sorting permutation $\permG$ from the building blocks above. As explained in Section~\ref{sec:radix-sort}, it goes through the bits of the input from LSB to MSB and computes and composes a permutation in each step. Figure~\ref{fig:sorting} illustrates the process, and Algorithm~\ref{alg:GenSortPermAll} gives the pseudocode.

\begin{algorithm}[t]
    \small
    \LinesNumbered
    \DontPrintSemicolon
    \SetKwInOut{Input}{input}\SetKwInOut{Output}{output}
    \SetKwFunction{Protocol}{$\gensortperm$}
    \SetKwProg{myalg}{Algorithm}{}{}
        \myalg{\Protocol{}}{
        \Input{$\party_i$ holds $\bsharevector{\inp}{}{}{i}$ and the initial $\pshare{\permG}{}{}{i}$ for $i \in \{0,1\}$}
        \Output{$\party_0$ and $\party_1$ hold shares of the inverse sorting permutation $\permG$}
        $\party_{0}$, $\party_{1}$ and $\helper$ execute the following:\;
            \For{$k \in \{0,1,..., \numbit-1\}$}{
                $\bshare{\sortedbits}{}{}{i} \gets \applyperm(\pshare{\permG}{}{}{i}, \bsharevector{\inp}{k}{}{i})$ \;
                $\ashare{\sortedbits}{}{}{i}{} \gets \BtoA(\bshare{\sortedbits}{}{}{i}) $\;
                $\ashare{\permC}{}{}{i}{} \gets \genperm(\ashare{\sortedbits}{}{}{i}{})$\;
                $\pshare{\permG}{}{}{i} \gets \compperm(\pshare{\permG}{}{}{i}, \ashare{\permC}{}{}{i}{}) $\;   
        }
    }
    \caption{Generate Sorting Permutation}
    \label{alg:GenSortPermAll}
\end{algorithm}

$\gensortperm$ takes the Boolean shares of the input and the shares of the initial permutation. In each round, it first applies the inverse of the permutation composed so far, $\permG$, to the current bits, so that the order from the previous bits is kept (line~3). Then it converts the permuted bits into arithmetic shares (line~4), because $\genperm$ works on arithmetic shares. Next, $\genperm$ computes the inverse sorting permutation for the current bit (line~5). Finally, $\compperm$ composes this permutation with $\permG$ (line~6). The parties repeat these steps for all bits. For simplicity, Algorithm~\ref{alg:GenSortPermAll} shows all steps in one loop and starts with the identity permutation. When the initial permutation is the identity, we omit it as an input, as in Algorithm~\ref{alg:knn}. In the first round, $\applyperm$ is not needed, since $\permG$ is the identity, and the proxies only send their masked permutation shares. In each round, $\applyperm$ and $\compperm$ use the same fresh masks $\comPerm$, $\vec\eta$ and $\vec\psi$, and the $\helper$ keeps the masked permutation from $\applyperm$ for $\compperm$.

\subsection{Apply Sorting Permutation}

\begin{algorithm}[t]
    \LinesNumbered
    \footnotesize
    \DontPrintSemicolon
    \SetKwInOut{Input}{input}
    \SetKwInOut{Output}{output}
    \SetKwInOut{Common}{commons}
    \SetKwFunction{Protocol}{$\applypermall$}
    \SetKwProg{myalg}{Algorithm}{}{}
    
    \myalg{\Protocol{}}{
        \Input{$\party_i$ holds $\pshare{\permG}{}{}{i}$ and $\asharevector{\inp}{}{}{i}{}$ for $i\in\{0,1\}$}
        \Output{Shares of sorted $\inp$}
        \Common{$\party_0$ and $\party_1$ hold a fresh common permutation $\comPerm$, $\asharevector{u}{}{}{i}{}$ s.t. $u=0$ and a fresh common random vector $\vec\zeta$} 
        
        $\party_0$ executes the lines 2-5\;
        Generate a random number vector $\rn$\;
        Send $\perm{\pshare{\permG}{}{{-1}}{0}}{\rn}$ to $\party_1$\;
        $\asharevector{\inp'}{}{}{0}{} \gets \asharevector{\inp}{}{}{0}{} + \rn + \asharevector{u}{}{}{0}{}$\;
        Send $\perm{\comPerm}{\pshare{\permG}{}{}{0}}$ and $\perm{\comPerm}{\asharevector{\inp'}{}{}{0}{}}$ to $\helper$\;
        
        $\party_1$ executes the lines 7-9\;
        Receive $\perm{\pshare{\permG}{}{{-1}}{0}}{\rn}$\;
        $\perm{\permG^{-1}}{\rn} \gets \perm{\pshare{\permG}{}{{-1}}{1}}{\perm{\pshare{\permG}{}{{-1}}{0}}{\rn}}$\;
        Send $\pshare{\permG}{}{}{1}$ and $\perm{\comPerm}{(\asharevector{\inp}{}{}{1}{}+\asharevector{u}{}{}{1}{})}$ to $\helper$\;
        
        $\Helper$ executes the lines $11-15$\;
        Receive $\perm{\comPerm}{\pshare{\permG}{}{}{0}}$, $\perm{\comPerm}{\asharevector{\inp'}{}{}{0}{}}$ from $\party_0$ and $\pshare{\permG}{}{}{1}$, $\perm{\comPerm}{(\asharevector{\inp}{}{}{1}{} + \asharevector{u}{}{}{1}{})}$ from $\party_1$\;
        
        $\perm{\comPerm}{\permG} \gets \perm{\perm{\comPerm}{\pshare{\permG}{}{}{0}}}{\pshare{\permG}{}{}{1}}$\;
        $\perm{\comPerm}{\inpvec'} \gets \perm{\comPerm}{\asharevector{\inp'}{}{}{0}{}} + \perm{\comPerm}{(\asharevector{\inp}{}{}{1}{} + \asharevector{u}{}{}{1}{})}$\;
        $\vec{v} \gets \perm{(\perm{\comPerm}{\permG})^{-1}}{\perm{\comPerm}{\inpvec'}}$\;
        
        Create arithmetic shares of $\vec{v}$ and 
        send $\asharevector{v}{}{}{i}{}$ to $\party_i$\;
        $\party_0$ and  $\party_1$ receive $\asharevector{v}{}{}{i}{}$\;
        $\party_0$: $\asharevector{\inp}{}{}{0}{} \gets \asharevector{v}{}{}{0}{}+\vec\zeta$\;
        $\party_1$: $\asharevector{\inp}{}{}{1}{} \gets \asharevector{v}{}{}{1}{}-(\perm{\permG^{-1}}{\rn})-\vec\zeta$\;
        }    
        \caption{Apply Permutation}
    \label{alg:applypermall}
\end{algorithm}

After $\gensortperm$, the proxies hold shares of the inverse sorting permutation $\permG$. They apply the inverse of $\permG$ to the shared input array $\inpvec$ to get the sorted array (Algorithm~\ref{alg:applypermall}). The protocol is similar to $\applyperm$, but it works on arithmetic shares.
%Consequently, the addition operation is utilized for masking, replacing the XOR operation used in $\applyperm$. 
Since the shares are arithmetic, the proxies mask with addition instead of XOR. $\party_0$ generates a random vector $\rn$, adds it and its share of zero to its input share, and sends $\perm{\pshare{\permG}{}{{-1}}{0}}{\rn}$ to $\party_1$. $\party_1$ applies its own share to this vector and gets $\perm{\permG^{-1}}{\rn}$, which it uses later to remove the mask. $\party_1$ adds its share of zero to its input share. Both proxies shuffle their masked input shares with a fresh common permutation $\comPerm$ and send them to the $\helper$. $\party_0$ also sends its permutation share shuffled with $\comPerm$. Unlike in $\applyperm$, $\party_1$ sends its permutation share as it is. The $\helper$ created this share in the last $\compperm$, so it learns nothing new from it. The $\helper$ reconstructs the masked input array and the masked permutation $\perm{\comPerm}{\permG}$, applies its inverse and sends fresh shares of the result to the proxies.

Finally, $\party_1$ subtracts $\perm{\permG^{-1}}{\rn}$ from its share. The $\helper$ created the share of $\party_0$, so the proxies also add a fresh share of zero $\vec\zeta$, and they hold fresh shares of the sorted array. Section~\ref{sec:secanalysis} gives the security and correctness analysis of this protocol.
%after permuting it with $\pshare{(\permG^{-1})}{}{}{0}$. The random vector here comprises numbers rather than bits due to the share type. Subsequently, it proceeds to mask its input shares by adding the random vector it generated. As a last step of concealment, $\party_0$ shuffles them using a common random permutation before sending them to the $\helper$. Similar to the approach in $\applyperm$, $\party_0$ constructs a permuted random array and transmits permutation and input shares after executing necessary permutation operations. Upon receiving the masked and permuted shares, the $\helper$ reconstructs $\inpvec'$ using local addition and permutation operations and then sends the freshly shared result to the proxies. The final step is $\party_1$ eliminating the random numbers' effect by subtracting the permuted r values, ($\perm{\permG^{-1}}{\crn}$), from its share. A detailed correctness analysis of Algorithm \ref{alg:applypermall} is given in Appendix \ref{sec:semihonestsecanal}. Also, Algorithm \ref{alg:applypermall} has been implemented for both 64-bit and 128-bit versions. While the core algorithm remains unchanged, the data type is extended to 128-bit in the latter version.

\subsection{Secure 3-Party Sorting Protocol}\label{sec:SortingProtocol}
We combine the protocols above as follows. First, $\AtoB$ performs the bit decomposition. Next, $\gensortperm$ generates the inverse sorting permutation by iteratively computing and composing permutations for each bit. Lastly, $\applypermall$ applies it to the arithmetic shares of the input to produce the sorted array.

% \begin{algorithm}[t]
%     \footnotesize
%     \DontPrintSemicolon
%     \SetKwInOut{Input}{input}\SetKwInOut{Output}{output}
%     \SetKwFunction{Protocol}{$\mathrm{\app}$}
%     \SetKwProg{myalg}{Algorithm}{}{}
%         \myalg{\Protocol{}}{
%         \Input{$\party_0$ and $\party_1$ hold $\asharevector{\inp}{}{}{0}{}$ and $\asharevector{\inp}{}{}{1}{}$ respectively}   
%         \Output{$\party_0$ and $\party_1$ get the secret shares of the sorted $\inpvec$}
%         $\party_{0}$, $\party_{1}$ and $\helper$ execute the following:\;
%         $\bsharevector{\inp}{}{}{i} \gets \AtoB(\asharevector{\inp}{}{}{i}{})$\;
%         $\pshare{\permG}{}{}{i} \gets \gensortperm(\bshare{\inpvec}{}{}{i}, \pshare{\permG}{}{}{i})$ \Comment{initial $\pshare{\permG}{}{}{i} \gets \{1, 2, ... \arrlen\}$}\;
%         $\asharevector{\inp}{}{}{i}{} \gets \applypermall(\pshare{\permG}{}{}{i}, \asharevector{\inp}{}{}{i}{})$ \;
%     }
%     \caption{Secure Stable Sort}
%     \label{alg:sort}
% \end{algorithm}

%---------------------------------------------------------------------------------------------------------

% 7611296253.526026814
% 21473789352.126602524
% 18538548575.253108252

\section{Security Analysis}\label{sec:secanalysis}
We prove security in the real/ideal simulation paradigm. We assume truly random masks. The PRG of the implementation adds only a negligible advantage. For any semi-honest adversary $\adv$ that corrupts one party, a simulator $\simu$ produces a view that is indistinguishable from the real execution. Appendix~\ref{appx:security} gives the ideal functionalities of all primitives (Functionalities~\ref{func:a2b}--\ref{func:applypermall}) and the full proofs. All primitives share one simulation strategy.

\begin{lemma}[Simulation strategy]\label{lem:simstrategy} In each primitive the corrupted party's view is perfectly simulatable: 

\emph{Helper corrupted:} every message the $\helper$ receives is of one of two kinds. Most messages are masked with fresh randomness of the proxies that the $\helper$ does not hold: an additive mask $\crn$, a Boolean mask $\vec\rho$, a share of zero, or a one-sided random permutation such as $\comPerm$. In each primitive (and for $\applyperm$ and $\compperm$ of one round together, since they share masks), these messages can be ordered so that each one is a bijective function of a fresh mask that the earlier ones do not depend on. Their joint distribution is then the same for any fixed input shares, even if the $\helper$ knows the input shares, and $\simu$ can sample it with fresh randomness. For a permutation mask, this needs the masked value to be a permutation. The other messages are values that the $\helper$ created itself in an earlier call, such as $\pshare{\permG}{}{}{1}$ in $\applypermall$. Now take all messages of one run of the sort in time order. A message of the first kind is uniform given the input and all earlier messages, because its masks are fresh, and a message of the second kind is fixed by the earlier view. Hence the joint view of the $\helper$ over all calls consists of its own randomness and fresh uniform values, independent of the input, and $\simu$ samples them. The shares that the $\helper$ returns are its own randomness. Note that a permutation alone is not a mask for a vector, since it keeps the multiset of the values. Also, masking a permutation on both sides with the same $\comPerm$ does not hide it, since the conjugate $\perm{\perm{\comPerm}{\permG}}{\comPerm^{-1}}$ keeps the cycle structure of $\permG$. Our protocols avoid both. 

\emph{Proxy corrupted:} the outgoing messages of a semi-honest proxy are determined by inputs that $\simu$ holds. From the $\helper$, the proxy receives only fresh random shares, which $\simu$ derives from the output of the ideal functionality. From the other proxy, it receives only values that are masked with fresh randomness of that proxy, such as $\perm{\pshare{\permG}{}{{-1}}{0}}{\rb}$ in $\applyperm$. These values are uniform, and $\simu$ samples them. Hybrid calls ($F_{\boolsub}$, $F_{\mux}$) use their ideal outputs. 
\end{lemma}

\begin{theorem}[Semi-honest security]\label{thm:semihonest}
Against a semi-honest adversary that corrupts one of $\party_0$, $\party_1$ and $\helper$, the sorting protocol of Section~\ref{sec:SortingProtocol} securely realizes $\func{\app}$. For a corrupted proxy, each of $\AtoB$, $\BtoA$, $\genperm$, $\applyperm$, $\compperm$ and $\applypermall$ also realizes its ideal functionality.
\end{theorem}

\begin{proof}[Proof sketch]
For each primitive, Lemma~\ref{lem:simstrategy} gives the simulator. A corrupted proxy receives fresh random shares from the $\helper$ and values that the other proxy masks with fresh randomness. A corrupted $\helper$ receives only values that are bijective functions of fresh masks of the proxies, or values that it created itself. The most delicate case is $\compperm$ together with $\applyperm$ of the same round, because the two steps share the masks $\comPerm$, $\vec\eta$ and $\vec\psi$. The masked permutation share of $\party_0$ is a bijective function of $\comPerm$, the masked share of $\party_1$ is a bijective function of $\vec\eta$, and the masked $\permC'$ is a bijective function of $\vec\psi$, while the fresh share of zero $\vec\zeta$ hides the shares of $\permC'$. Hence the joint distribution of these values does not depend on the inputs, even though the $\helper$ knows the share of $\party_1$ that it created in the previous round (Theorem~\ref{thm:compperm}). Every call uses fresh masks, so the joint view of the $\helper$ over the whole sort can be simulated. We use this direct argument instead of composition, because the $\helper$ creates some intermediate shares. At the end of $\applypermall$, the proxies add a fresh share of zero, so the output shares do not depend on this view (Theorem~\ref{theorem:sort}). Appendix~\ref{appx:security} gives the full proofs and the correctness arguments.
\end{proof}

\section{Verification Mechanism} \label{sec:malicioussec}
\providecommand{\rss}[1]{[\![#1]\!]}
\providecommand{\rssb}[1]{[\![#1]\!]^{B}}
For settings where one party may deviate from the protocol, we add an optional verification layer. The verified mode changes a few steps of the sorting protocol of Section~\ref{sec:Method} and checks its result once at the end. In $\compperm$, the $\helper$ checks that the permutation it shares is valid, and if it is not, it shares a fresh random permutation instead. This takes one pass over $\arrlen$ values per round. The proxies check that the permutation shares they get back from the $\helper$ are permutations. Finally, $\BtoA$ and the $\mux$ in $\genperm$ are changed so that a deviating $\helper$ learns nothing from $\permC$, as described below. Otherwise, the parties run the semi-honest sort as before. We do not authenticate every intermediate value, because this would remove most of the benefit of the helper-assisted design.

A deviating party may try to make the honest parties accept a wrong sorted output without noticing it. The layer detects a wrong sorted output, except with a small probability. If the later steps, such as the AUC computation, run without deviation, their result is then also correct. The trade-off is that the result of the final check can leak one bit per run. Dual execution~\cite{mohassel2006,huang2012} makes a similar trade-off to avoid the cost of full malicious security.

Our $2$-out-of-$2$ shares carry no MACs, so a proxy cannot check the shares that it receives from the other proxy. For example, assume that the proxies open the $\msb$ of each difference $a_{j+1}-a_j$. A deviating proxy can change the opened bits, and the other proxy cannot detect this. Our check therefore uses the fact that our setting has three parties and at most one corrupted party. For the check only, we move the data into $2$-out-of-$3$ replicated sharing~\cite{araki2016}, where each share is held by two parties. On these shares, the parties compute one bit that tells whether the output is a sorted permutation of the input. They use existing protocols that are secure against one malicious party~\cite{araki2017,chida2018,boyle2019}, and they open only this bit. Algorithm~\ref{alg:malicious} gives the layer.

\begin{algorithm}[t]
    \LinesNumbered
    \footnotesize
    \DontPrintSemicolon
    \SetKwInOut{Input}{input}\SetKwInOut{Output}{output}
    \SetKwFunction{Protocol}{$\mathrm{VerifiedSort}$}
    \SetKwProg{myalg}{Algorithm}{}{}
        \myalg{\Protocol{}}{
        \Input{The data owners share each $a_j$ as $\rss{a_j}$ and $\rssb{a_j}$}
        \Output{$\rss{\vec{b}}$ with $\vec{b}=\mathrm{sort}(\inpvec)$, or abort}
        $\party_0$ sets $\ashare{a}{}{}{0}{j}\gets a_{j,1}+a_{j,2}+r_j$ and $\party_1$ sets $\ashare{a}{}{}{1}{j}\gets a_{j,3}-r_j$ \Comment{$r_j$ from the seed of the proxies}\;
        $\party_0$, $\party_1$ and $\helper$ run the sort of Section~\ref{sec:SortingProtocol} with the changes of this section and get $\ashare{b}{}{}{i}{j}$\;
        $\party_0$ and $\party_1$ reshare $\vec{b}$ into $\rss{\vec{b}}$ \Comment{one round}\;
        All parties draw a public random $z\in\mathbb{F}_{2^{\lambda}}$\;
        In replicated sharing, with verified AND gates and multiplications:\;
        \Indp
        $\rssb{b_j}\gets\AtoB(\rss{b_j})$ for $j\in\{1,\dots,\arrlen\}$\;
        $\rssb{g_j}\gets\mathrm{GT}(\rssb{b_j},\rssb{b_{j+1}})$ for $j\in\{1,\dots,\arrlen-1\}$\;
        $\rssb{e_{\mathrm{ord}}}\gets\bigvee_{j}\rssb{g_j}$\;
        $\rssb{D_{\mathrm{set}}}\gets\prod_{j}(z-\phi(a_j))-\prod_{j}(z-\phi(b_j))$ in $\mathbb{F}_{2^{\lambda}}$\;
        $\rssb{e_{\mathrm{set}}}\gets\bigvee_{k}\rssb{D_{\mathrm{set}}[k]}$\;
        \Indm
        The parties open $e=e_{\mathrm{ord}}\vee e_{\mathrm{set}}$ and abort unless $e=0$\;
}
    \caption{Verification Against Malicious Deviations of A Party}
    \label{alg:malicious}
\end{algorithm}

\paragraph{Replicated sharing.}
A value $x$ is shared as $x=x_1+x_2+x_3$. $\party_0$ holds $(x_1,x_2)$, $\party_1$ holds $(x_2,x_3)$ and $\helper$ holds $(x_3,x_1)$. We write $\rss{x}$ for this sharing and $\rssb{x}$ for the same sharing of the bits of $x$ with XOR. Each party sees two random components, so it learns nothing about $x$. Each component is known to two parties, and at least one of them is honest, so the shares of the honest parties fix the value of $x$. Additions are local. An AND gate or a multiplication costs one element per party and one round~\cite{araki2016}. To be secure against one malicious party, the parties verify every AND gate and every multiplication before they open any value. For AND gates, this can be done with cut-and-choose on triples~\cite{araki2017} or with distributed zero-knowledge proofs~\cite{boyle2019}. For multiplications in a large field, we use the check of~\cite{chida2018}. If a verification fails, the parties abort. Such an abort does not depend on the data.

\paragraph{Input sharing.}
In the verified mode, the data owners give their inputs in replicated form. A data owner picks two seeds for its values. It sends the first seed to $\party_0$ and the $\helper$, and the second seed to $\party_1$ and the $\helper$. The receivers expand the seeds into $a_{j,1}$ and $a_{j,3}$, and the data owner sends $a_{j,2}=a_j-a_{j,1}-a_{j,3}$ to both proxies. In the same way, it shares the bits of $a_j$ with XOR, which the multiset test below needs. This way, the $\helper$ receives only seeds. For the sort, $\party_0$ sets its additive share to $a_{j,1}+a_{j,2}+r_j$ and $\party_1$ sets it to $a_{j,3}-r_j$, where $r_j$ comes from the seed of the two proxies. This step is local. The $\helper$ does not know $r_j$, so it learns nothing about the additive shares, as in the semi-honest protocol. This means that the verified mode takes its inputs from the data owners, not from an earlier semi-honest computation such as the distances in kNN.

\paragraph{Sorting and resharing.}
The parties run the sort of Section~\ref{sec:SortingProtocol} with the changes of this section and get additive shares of the output $\vec{b}$. Then the proxies reshare $\vec{b}$. $\party_0$ and the $\helper$ expand a common seed into $b_{j,1}$, and $\party_1$ and the $\helper$ expand another common seed into $b_{j,3}$. $\party_0$ sends $\ashare{b}{}{}{0}{j}-b_{j,1}$ to $\party_1$, and $\party_1$ sends $\ashare{b}{}{}{1}{j}-b_{j,3}$ to $\party_0$. Each proxy adds the two values and gets $b_{j,2}$. This takes one round. A deviating party can cheat during the sort or send a wrong value here. In both cases, it can only change the shared vector $\vec{b}$. After this step, $\vec{b}$ is fixed by the shares of the honest parties, and the check decides whether it is correct.

\paragraph{Order test.}
The parties convert each $b_j$ into all its $64$ bits with the $\AtoB$ of~\cite{mohassel2018aby3}, also when the sort processes only $\numbit<64$ bits. Each component of $b_j$ is known to two parties, so it enters a Boolean adder without extra communication, and a three-input adder gives $\rssb{b_j}$ with about $128$ AND gates. For each pair of neighbours, the parties compute $g_j=[\,b_j>b_{j+1}\,]$ with a comparison circuit of about $64$ AND gates. The output is in ascending order exactly when all $g_j$ are zero. The comparison is unsigned, so it checks the same order as the sort. For signed values, the parties flip the most significant bit before the comparison, in the same way as in the sort. The parties compute $e_{\mathrm{ord}}$ as the OR of all $g_j$.

\paragraph{Multiset test.}
The output must also contain exactly the input items. We test this in the field $\mathbb{F}_{2^{\lambda}}$ with $\lambda=128$. Let $\phi$ map the $64$ bits of a value to the field element that has these bits as coefficients. This map is linear, so XOR shares of the bits are also shares of $\phi(a)$ in the field, and no conversion is needed. If the items carry payloads, $\phi$ maps the whole record of key and payload, as long as it has at most $\lambda$ bits. Our implementation sorts keys only. After the resharing, the parties draw a public random $z\in\mathbb{F}_{2^{\lambda}}$. Each pair of parties shares a PRG seed, so each party computes its two parts of a random value in replicated sharing, and the parties open it. Before a party sends its parts, both other parties confirm that they have received all messages of the resharing, so $\vec{b}$ is fixed before any party can compute $z$. Each party gets the missing part from both other parties and aborts if the two copies differ. Since one part of $z$ comes from the seed of the two honest parties, a deviating party can neither change nor predict it. They compute
\[
D_{\mathrm{set}}=\prod_{j=1}^{\arrlen}\big(z-\phi(a_j)\big)-\prod_{j=1}^{\arrlen}\big(z-\phi(b_j)\big)
\]
with $2(\arrlen-1)$ multiplications in a tree of depth $\lceil\log\arrlen\rceil$. If the two multisets are equal, then $D_{\mathrm{set}}=0$. If they differ, $D_{\mathrm{set}}$ is a non-zero polynomial in $z$ of degree at most $\arrlen-1$, so $D_{\mathrm{set}}=0$ holds with probability at most $(\arrlen-1)/2^{\lambda}$. The parties compute $e_{\mathrm{set}}$ as the OR of the $\lambda$ bits of $D_{\mathrm{set}}$. We use a field on purpose. In $\ring$ the same test is not sound, because the ring has zero divisors. For example, $2^{63}z$ is zero for every even $z$.

\paragraph{Opening and output.}
The parties compute $e=e_{\mathrm{ord}}\vee e_{\mathrm{set}}$ and open only $e$. Each party receives its missing component of $e$ from one party and a hash of it from the other party, so a wrong component is detected~\cite{araki2017}. The parties accept $\vec{b}$ only if $e=0$, and they abort otherwise. An output receiver gets each component of $b_j$ from both parties that hold it and aborts if the two copies differ. If the output is used in a later computation of the framework, the proxies form additive shares from $\rss{\vec{b}}$ with a fresh common mask, as in the input step. The later computation then has only the guarantees of its own protocols, since the check covers only the sort.

\paragraph{Protecting $\permC$.}
The idea is that the $\helper$ never sees a value that it can link to an input position. In each radix round, the $\helper$ takes part in three steps whose output goes into $\permC$: $\applyperm$, the $\BtoA$ of the current bits and the $\mux$ call in $\genperm$. If a deviating $\helper$ adds an error to the output of $\BtoA$ or the $\mux$, $\permC$ may not be a permutation any more. In $\compperm$, the $\helper$ sees $\permC$ in a random order, so the values that are missing or repeated could tell it something about the input, for example where an item goes. We therefore change these three steps.

For $\BtoA$, the $\helper$ generates and distributes shares of random bits $t$, each with Boolean shares $t=t_0\oplus t_1$ and arithmetic shares $t=t'_0+t'_1$ in the ring of the permutation shares. Most of these shares come from seeds, and the $\helper$ sends one ring element per bit. To convert a bit $x$, the proxies open $c=x\oplus t$ to each other and set $x=c+(1-2c)t$ locally. The $\helper$ does not see $c$. Before they use the bits, the proxies check them. They put the bits in a random order, which they derive from a fresh output of their common PRG, the grouping seed. They show this seed to the $\helper$ only after both have confirmed that they received all bits of the round. They open the first $64$ bits completely and check that both forms agree. They split the other bits into groups of $\beta$. The first bit $t$ of a group is used. For every other bit $\tilde t$ of the group, the proxies open $d=t\oplus\tilde t$ and check that the arithmetic shares give $\tilde t=t$ if $d=0$ and $\tilde t=1-t$ if $d=1$. A deviating proxy could send a wrong share of $d$, so that the other proxy checks the wrong equation and the result depends on $t$. To prevent this, the $\helper$, which knows all bits, sends the SHA-256 hash of all values $d$ of the round. Each proxy compares it with the opened $d$ before it computes or sends anything for the arithmetic check. Both proxies send the grouping seed, and the $\helper$ aborts if the two seeds differ. The parties abort at once if a check fails. A faulty bit passes the check only if all bits of its group have the same error. We choose $\beta$ so that this happens with probability at most $2^{-40}$ over all $\numbit$ rounds, for example $\beta=4$ for $\arrlen=10^6$ and $\beta=3$ for $\arrlen\geq 5\cdot 10^6$ (Appendix~\ref{appx:dabitbound}). The opened bits are needed, because a $\helper$ that gives all bits the same error passes every group.

For the $\mux$, the only message of the $\helper$ is its output share, so a deviating $\helper$ can only add an error to some outputs. Before the call, the proxies shuffle the inputs of the $\mux$ with a fresh random permutation $\vec\mu$ that they share, and they undo the shuffle afterwards. An error at position $p$ then hits the item $\vec\mu^{-1}(p)$, which the $\helper$ does not know. Since $\permC$ is a permutation, the value of $\permC$ at an unknown random item is uniform, whatever the input is. The values that the $\helper$ sees in $\compperm$ thus have the same distribution for every input. Such an error can only make the result wrong, and the final check detects this.

In $\applyperm$, the $\helper$ creates the shares of the permuted bits, so it can flip some of them without knowing their values. It knows the positions of these bits in the order given by $\vec\psi$. If $\compperm$ used the same $\vec\psi$, the $\helper$ would see where these items go, which depends on the input. In the verified mode, $\compperm$ therefore uses fresh masks $\comPerm$, $\vec\eta$ and $\vec\psi$, and the proxies send their masked permutation shares again, as in the first round. A flipped bit can then only change the result, which the final check detects.

\paragraph{Ideal functionality.}
Functionality~\ref{func:vsort} states what the verified mode achieves. The adversary describes the effect of its deviation as a probabilistic function $f$ from the input to an output vector, which does not need to be efficient. This makes $\func{\mathrm{VSort}}$ a leakage-aware functionality, not a standard one. The functionality computes $\vec{b}=f(\inpvec)$ and gives the adversary one bit $e$, which says whether $\vec{b}$ is a sorted permutation of $\inpvec$. If it is not, or if the adversary then asks for an abort, the honest parties abort. Otherwise, they get $\vec{b}$. An honest run corresponds to $f=\mathrm{sort}$. An accepted output is then always correct, and $e$ is the only information about the input that the adversary gets. This is the notion of security with abort and one-bit leakage from dual execution~\cite{mohassel2006,huang2012}. In our implementation, the cut-and-choose parameters of the check give a cheating probability of at most $2^{-40}$, and the check of the random bits of $\BtoA$ has the same bound, which gives the layer about 40 bits of statistical security.

\begin{Functionality}[t]
    \LinesNotNumbered
    \DontPrintSemicolon
    \SetKwFunction{algo}{$\func{\mathrm{VSort}}$}
    \SetKwProg{myalg}{Functionality}{}{}
    \myalg{\algo{$(\text{sid})$}}{
    \scriptsize
        \textbf{Input:}\;
        \Indp
            1. Receives the input vector $\inpvec\in(\ring)^{\arrlen}$ from the data owners.\;
            2. Receives from $\simu$ either $\mathsf{abort}$ or a probabilistic function $f$, not necessarily efficient, that maps $\inpvec$ to a vector in $(\ring)^{\arrlen}$.\;
        \Indm
        \textbf{Computation:}\;
        \Indp
            1. If $\simu$ sent $\mathsf{abort}$, set $e=1$.\;
            2. Otherwise, compute $\vec{b}=f(\inpvec)$. Set $e=0$ if $\vec{b}$ is a sorted permutation of $\inpvec$, and $e=1$ otherwise. If the items carry payloads, any order of items with equal keys counts as sorted.\;
        \Indm
        \textbf{Output:}\;
        \Indp
            1. Sends $e$ to $\simu$.\;
            2. Receives $\mathsf{continue}$ or $\mathsf{abort}$ from $\simu$. If $e=1$ or $\simu$ sent $\mathsf{abort}$, sends $\mathsf{abort}$ to the honest parties.\;
            3. Otherwise, sends replicated shares of $\vec{b}$ to the parties, where $\simu$ chooses the components of the corrupted party, and sends $\vec{b}$ to the output receiver.\;
        \Indm
    }
    \caption{Ideal Functionality for the Verified Sort}
    \label{func:vsort}
\end{Functionality}

\begin{theorem}[Correctness with abort and one-bit leakage]\label{thm:integrity}
Let at most one of $\party_0$, $\party_1$ and $\helper$ be corrupted, and let the data owners be honest. Let the check be computed with protocols that are secure with abort against one malicious party, with statistical error $\epsilon_{\mathrm{ver}}$, and let $\epsilon=(\arrlen-1)/2^{\lambda}+\epsilon_{\mathrm{ver}}$. Then Algorithm~\ref{alg:malicious} computationally realizes $\func{\mathrm{VSort}}$. The distinguishing advantage is at most a statistical error $\epsilon$ if a proxy is corrupted and $\epsilon+2^{-40}$ if the $\helper$ is corrupted, plus a negligible term from the PRG and the hash function. In particular, up to the negligible term, (i) the probability that the honest parties accept a $\vec{b}$ that is not a sorted permutation of $\inpvec$ is at most $\epsilon$, (ii) if a proxy is corrupted, the only information about the input that it learns is the result $e$ of the final check, except with probability at most $\epsilon$, and (iii) if the $\helper$ is corrupted, the same holds, except with probability at most $\epsilon+2^{-40}$.
\end{theorem}

\begin{proof}
(i) The input shares come from the honest data owners. After the resharing, the honest parties hold components of $\rss{\vec{b}}$ that fix $\vec{b}$, whatever the corrupted party did before. Hence both $\inpvec$ and $\vec{b}$ are fixed before $z$ is drawn. The check protocols are secure with abort on the sharing that the honest components define, because a corrupted party that keeps a different copy of a component acts like a party with the right copy that sends wrong messages. By the security of the check protocols, the opened bit equals $e_{\mathrm{ord}}\vee e_{\mathrm{set}}$ for these two vectors, or the parties abort, except with probability $\epsilon_{\mathrm{ver}}$. If $e=0$, all $g_j$ are zero, so $\vec{b}$ is in ascending order. Also $D_{\mathrm{set}}=0$, and by the Schwartz--Zippel lemma this happens for different multisets with probability at most $(\arrlen-1)/2^{\lambda}$. A vector that is in ascending order and has the same multiset as $\inpvec$ is a sorted permutation of $\inpvec$. A union bound gives the claim.

(ii) Let a proxy be corrupted. During the sort, it receives only fresh random shares from the $\helper$ and values that the honest parties mask with randomness that it does not hold. For additive and Boolean masks, the masked value is uniform for any input, so this stays true when the proxy deviates. In the $\BtoA$ of this section, the proxy receives $c=x\oplus t$, which the random bit $t$ of the honest $\helper$ hides, so $t$ must stay hidden. The other values of the check are the opened bits, which are never used, the values $d=t\oplus\tilde t$, which are independent of $t$ because $\tilde t$ is uniform and never used, the hash of $d$ from the $\helper$, and the hash of the other proxy. The other proxy computes its hash only with the values $d$ that the $\helper$ fixed, so the corrupted proxy can compute this hash itself. If the corrupted proxy lies about its share of $d$, about the grouping seed or about its share of the arithmetic check, the other proxy or the $\helper$ aborts whatever $t$ is. A lie about the opened bits can only make the check fail depending on these bits, which are independent of $t$ and of the input. As a result, no message and no abort depends on $t$ or on the input. The only received values whose distribution could depend on a deviation are the new permutation shares in $\compperm$. They are uniform only if the permutation that the $\helper$ shares is valid, and a deviating proxy could break this, for example by changing its share of $\permC$. This is why the $\helper$ checks this permutation and shares a fresh random permutation if it is not valid. Then the received shares are uniform, and the deviation only makes the result wrong, which the check detects. In the resharing, each received value is masked by a component that the proxy does not know, so the view of the proxy up to the check can be simulated without the input. The check protocols are secure with abort, so the rest of the view can be simulated from the opened bit $e$. Hence the corrupted proxy learns only $e$.

(iii) Let the $\helper$ be corrupted. In the sort, every value that it receives is masked with fresh randomness of the proxies, as in Lemma~\ref{lem:simstrategy}. The only exception is the masked $\permC$ that it reconstructs in $\compperm$. The random bits that the $\helper$ hands out are checked before they are used, and except with probability at most $2^{-40}$ every used bit is correct. The $\helper$ sees the order of the bits only after both proxies have received all of them, so it cannot choose its faulty bits based on their groups. It then knows which bit is used for which item, but it never sees $c$, and the converted shares reach it only inside the $\mux$, masked with fresh randomness of the proxies and shuffled with $\vec\mu$. Then the output of $\BtoA$ is correct, and $\permC$ is a permutation before the $\mux$ errors are added. This holds whatever the $\helper$ did in earlier steps, because a wrong bit or a wrong permutation share in $\applyperm$ or $\compperm$ only changes which permutation is computed. The proxies check that the permutation shares they receive are permutations, so the later masked messages stay uniform. In the $\mux$, the $\helper$ can only add errors at some positions. In $\compperm$, it sees the values of $\permC$ plus these errors, in the order given by the fresh mask $\vec\psi$ of $\compperm$. This mask is independent of all earlier messages, including the positions of the bits that the $\helper$ changed in $\applyperm$. In this order, the values of $\permC$ form a uniform random permutation. The errors sit at positions given by $\vec\mu$ and $\vec\psi$, which form another uniform random permutation, independent of the first one, because $\vec\mu$ is used nowhere else. Its view in $\compperm$ thus has the same distribution for every input. The aborts before the final check depend only on the messages of the $\helper$ or on random bits. Hence the view of the $\helper$ up to the check can be simulated without the input, and the rest of the view from $e$.

(iv) We now describe the simulator $\simu$ for $\func{\mathrm{VSort}}$. $\simu$ runs the adversary. Up to the check, it samples the values that are uniform in the real run and computes the values that earlier messages fix, such as the hashes. By (ii) and (iii), this view has the same distribution as in the real run, for every input. The messages of the adversary are then fixed by its view and its random tape. $\simu$ sends to $\func{\mathrm{VSort}}$ the following function $f$. On input $\inpvec$, $f$ samples the randomness of the honest parties conditioned on $\inpvec$ and the simulated view, runs the honest parties with the fixed messages of the adversary, and returns the vector $\vec{b}$ that the honest components fix after the resharing. In the real run, $\vec{b}$ has the same distribution given $\inpvec$ and the view, so $f(\inpvec)$ has the right distribution. Here we first replace the outputs of the PRG seeds that the corrupted party does not hold by truly random values, which changes the view only negligibly. $\simu$ itself is efficient, because it only runs the adversary and writes down $f$. The function $f$ may not be efficient, which $\func{\mathrm{VSort}}$ allows, since our guarantee only limits what the adversary learns to one bit. $\simu$ sets the components of the corrupted party as in the simulated view. When $\simu$ gets $e$, it simulates the check with the simulator of the check protocols, which needs only the opened bit. If the adversary then blocks the opening or the output, $\simu$ sends $\mathsf{abort}$, and otherwise $\mathsf{continue}$. By (i), the real check opens this bit, except with probability $\epsilon$. Hence the real and the ideal executions differ by at most $\epsilon$, and by at most $\epsilon+2^{-40}$ if the $\helper$ is corrupted.
\end{proof}

\paragraph{Remaining leakage.}
The bit $e$ can depend on the input, because a deviation in the sort can change the order in a data-dependent way. For example, if a deviating party swaps two neighbouring items, then $e=0$ exactly when the two items are equal. This is the notion of security with abort and one-bit leakage known from dual execution~\cite{mohassel2006,huang2012}. If the same data is sorted $k$ times, a deviating party can learn up to $k$ bits, so the parties should not sort the same data again without need, in particular not after an abort. If the items carry payloads, a deviating party can also change the order of items with equal keys. The output is then still sorted, but it may differ from the stable order.

\section{Experiments}\label{sec:results}
We implemented the protocols in C++20 (g++ 9, CMake 3.21) on Ubuntu 20.04 LTS. All secret sharing and all random values, such as random numbers and permutations, come from AES in counter mode with hardware AES instructions. Our implementation also uses multi-threading and CPU parallelization.

We run the experiments on 3 Google Cloud c2-standard-30 machines over Ubuntu 20.04 LTS. The machines are in the same region, each has 30 vCPU, 120 GB memory, and 32 Gbps default egress bandwidth. We reduced the bandwidth to 10 Gbps for comparison. All our times are the average of five runs. 

\subsection{Communication Complexity}\label{sec:comComp}
Table~\ref{tab:comm-summary} gives the communication of each component. With the permutation in compact shared form, the cost is $O(\numbit\arrlen\log\arrlen)$ bits.

\begin{table}[t]
\centering\footnotesize
\setlength{\tabcolsep}{4pt}
\caption{Communication of each component, for $\arrlen$ items and bit length $\numbit$. Permutation shares use $w$-bit ring elements, with $w=\lceil\log_2(\arrlen+1)\rceil$.}
\label{tab:comm-summary}
\begin{tabularx}{\columnwidth}{lX}
\toprule
Component & Communication (bits) \\
\midrule
$\AtoB$           & $9\numbit\arrlen$ \quad (once) \\
$\BtoA$           & $2\arrlen w+2\arrlen$ \quad (per bit) \\
$\genperm$        & $5\arrlen w$ \quad (per bit) \\
$\applyperm$      & $2\arrlen w+4\arrlen$ \quad (per bit) \\
$\compperm$       & $4\arrlen w$ \quad (per bit) \\
$\applypermall$   & $2\arrlen w+4\numbit\arrlen$ \quad (once) \\
\midrule
Full sort         & $13\numbit\arrlen w+19\numbit\arrlen+2\arrlen w$ \\
Excl.\ $\AtoB$, $\BtoA$ & $11\numbit\arrlen w+8\numbit\arrlen+2\arrlen w$ \\
\bottomrule
\end{tabularx}
\end{table}

We now derive the totals of Table~\ref{tab:comm-summary}. $\gensortperm$ runs $\applyperm$, $\BtoA$, $\genperm$ and $\compperm$ once for each of the $\numbit$ bits. In $\AtoB$, the proxies send $2\numbit\arrlen$ bits to the $\helper$ and get $2\numbit\arrlen$ back, and the $\numbit$ AND layers of the Boolean subtraction need $5\numbit\arrlen$. In the multiplexer, $\applyperm$ and $\applypermall$, the $\helper$ derives half of each returned share from a seed, so its reply costs one element per item. Adding the costs in Table~\ref{tab:comm-summary}, the full sort sends $13\numbit\arrlen w+19\numbit\arrlen+2\arrlen w$ bits, or $11\numbit\arrlen w+8\numbit\arrlen+2\arrlen w$ bits without $\AtoB$ and $\BtoA$. For $\arrlen{=}10^6$ and $\numbit{=}64$, this is about 17.9\,Gbit (14.6\,Gbit without them).

% \noindent{Per component:}

% $\AtoB$: each proxy sends and receives $\arrlen\cdot\numbit$ bits, totalling $4\arrlen\numbit$ (called once).

% $\BtoA$: each proxy sends $1$ bit per item, receives $\log\arrlen$, totalling $2\arrlen\log\arrlen+2\arrlen$. 

% $\genperm$: one $\mux$ call, $2\arrlen\log\arrlen$ per party, $6\arrlen\log\arrlen$ total.

% $\applyperm$ (bits): $2\arrlen\log\arrlen+5\arrlen$.

% $\compperm$: $2\arrlen\log\arrlen$ per party, $6\arrlen\log\arrlen$ total.

% $\applypermall$: $2\arrlen\log\arrlen+5\arrlen\numbit$ (called once).

We compare our work against \cite{HeavyHitters}, because it is the closest prior work. A key difference is that \cite{HeavyHitters} performs bit decomposition up front via~\cite{bitdeckikuchi}. In our protocol, bit decomposition is $\AtoB$ once and $\BtoA$ in each round of $\gensortperm$. For a fair comparison of communication, we omit bit decomposition on both sides. 

In \cite{HeavyHitters}, items are split into $\numbit_k$-bit keys and $\numbit_p$-bit payloads. Their unoptimized permutation generation costs $33\arrlen\log\arrlen\numbit_k$ bits and application $3\arrlen\log\arrlen+2\arrlen\numbit_p$. Our protocol has lower cost than these unoptimized bounds. With their concrete optimizations, their cost drops to about $11\arrlen\log\arrlen\numbit_k+9\arrlen\log\arrlen+7\arrlen\numbit_k+6\arrlen\numbit_p$.
Concretely, for $\arrlen{=}10^6$ and $\numbit_k{=}\numbit_p{=}64$, their formula gives about 15.1\,Gbit, against our 14.6\,Gbit without bit decomposition. So our communication is slightly lower than their optimized one.

In the verification layer, the final check costs each party about $2{,}730$ bits per item. Appendix~\ref{appx:vcost} gives the details.

\subsection{Sorting Experiments}
Our sorting protocol works on 64-bit values, because many applications need large numeric ranges and high precision.

To compare with the reported results of~\cite{HeavyHitters}, we also run our implementation on 32-bit inputs, with $\numbit=32$ in the same ring $\mathbb{Z}_{2^{64}}$. \cite{HeavyHitters} reports results only for 8 and 32 bits, and its code is not available. We take all its times from its Table 7.1 (column TOTAL). Its running time grows with the bit length, as expected for radix sort, so we project its 64-bit time by linear extrapolation from its 8-bit and 32-bit results. These numbers are estimates. \cite{HeavyHitters} used three c5.18xlarge machines with 72 vCPUs each and a 10\,Gbps network. Its authors report comparable times on c5.9xlarge machines with 36 vCPUs, and our machines have 30 vCPUs and the same bandwidth. Still, the times come from different testbeds and are not directly comparable.
\begin{table}[t]
\centering
\footnotesize
\setlength{\tabcolsep}{2pt}
\caption{Time of each component of our 64-bit sort (s)}
\label{tab:sorttiming}
\begin{tabular}{c c c c c c c c}
\toprule
Size & $\AtoB$ & $\applyperm$ & $\BtoA$ &
$\genperm$ &
$\compperm$ &
$\applypermall$ &
Total \\ \midrule
1M  & 0.375 & 0.557 & 0.317 & 1.224 & 0.640  & 0.015 & 3.301  \\
5M  & 1.756 & 3.838 & 2.333 & 6.198 & 3.783  & 0.099 & 18.568 \\
10M & 3.785 & 9.501 & 4.291 & 13.283 & 8.193 & 0.303 & 40.763 \\ \bottomrule
\end{tabular}%
\end{table}

\begin{table}[t]
\centering
\footnotesize
\caption{Semi-honest sorting time (s) compared with~\cite{HeavyHitters}}
\label{tab:sort-comp}
\setlength{\tabcolsep}{3pt} % reduce column padding
\begin{tabularx}{\columnwidth}{r X X X X X X X X}
\toprule
& \multicolumn{2}{c}{Gen. Sort Perm} & \multicolumn{2}{c}{Apply Perm} & \multicolumn{2}{c}{Sorting (32-bit)} & \multicolumn{2}{c}{Sorting (64-bit)} \\
\cmidrule(lr){2-3}\cmidrule(lr){4-5}\cmidrule(lr){6-7}\cmidrule(lr){8-9}
Size & \cite{HeavyHitters} & Ours & \cite{HeavyHitters} & Ours & \cite{HeavyHitters} & Ours & \cite{HeavyHitters}$^{\dagger}$ & Ours \\
\midrule
1M   & 2.084 & 1.746 & 0.087  & 0.018 & 2.261  & 2.139  & 4.137  & 3.301  \\
5M   & 13.947 & 8.282 & 0.653  & 0.122 & 14.964 & 10.193 & 29.309 & 18.568 \\
10M  & 34.922 & 18.606 & 1.434 & 0.315 & 37.159 & 22.756 & 73.352 & 40.763 \\
\bottomrule
\multicolumn{9}{c}{$^{\dagger}$Projected execution times}
\end{tabularx}
\end{table}
Table~\ref{tab:sorttiming} gives the time of each component of our 64-bit sort. The columns add up to 95--97\% of the total. The rest is local work between these steps, such as extracting and packing the bits and waiting for the masks of the next round. Table~\ref{tab:sort-comp} compares our total time for 32-bit and 64-bit inputs with~\cite{HeavyHitters}.

Our protocol is faster than~\cite{HeavyHitters} for all input sizes and both bit lengths. In the 32-bit setting, where~\cite{HeavyHitters} reports measured times, our protocol sorts 10 million elements in 22.756 seconds, while~\cite{HeavyHitters} reports 37.159 seconds, which is about $39\%$ less time. For 1M and 5M elements, our protocol needs about $5\%$ and $32\%$ less time. Against the quicksort of~\cite{SecureGraph}, which~\cite{HeavyHitters} lists in its Table 7.2 and which is faster than~\cite{HeavyHitters} at 10M elements, we need $57\%$, $35\%$ and $22\%$ less time. The difference in running time grows with the input size, mainly because our generation of the sorting permutation scales better.

The difference is larger for 64-bit inputs. Our native 64-bit implementation sorts 10 million elements in 40.763 seconds, while the projected time of~\cite{HeavyHitters} is 73.352 seconds. We use native 64-bit integers and avoid the costly prime-field operations of~\cite{HeavyHitters}. The permutation application step alone is $4.5\times$ to $5.4\times$ faster.

\begin{table}[t]
\centering
\footnotesize
\setlength{\tabcolsep}{3pt} % reduce column padding
\caption{Sorting time (s) with the verification layer. For~\cite{HeavyHitters}, $2^{-30}$ and $2^{-60}$ are its cheating probabilities.}
\label{tab:sort-comp-mal}
\begin{tabular}{rcccccc}
\toprule
 & \multicolumn{3}{c}{32-bit} & \multicolumn{3}{c}{64-bit} \\
\cmidrule(lr){2-4}\cmidrule(lr){5-7}
Size & \cite{HeavyHitters} $2^{-30}$ & \cite{HeavyHitters} $2^{-60}$ & Ours & \cite{HeavyHitters}$^{\dagger}$ $2^{-30}$ & \cite{HeavyHitters}$^{\dagger}$ $2^{-60}$ & Ours \\
\midrule
1M   & 5.585  & 10.644  & 5.140  & 10.578  & 20.718  & 7.807  \\
5M   & 36.668 & 76.222  & 23.606 & 70.825  & 150.859 & 35.936 \\
10M  & 85.702 & 169.343 & 52.870 & 168.123 & 332.392 & 81.696 \\
\bottomrule
\multicolumn{7}{c}{$^{\dagger}$Projected execution times}
\end{tabular}
\end{table}

Table~\ref{tab:sort-comp-mal} gives the sorting time with the verification layer. We list the two settings of~\cite{HeavyHitters} closest to our 40 bits of statistical security, with a cheating probability of $2^{-30}$ and $2^{-60}$. For 32-bit inputs, where we compare with measured times, our protocol is $1.1\times$ to $1.6\times$ faster than the $2^{-30}$ setting and $2.1\times$ to $3.2\times$ faster than the $2^{-60}$ setting. For these inputs, our final check still works on 64-bit values, so our times are slightly higher than necessary. For 64-bit inputs, our protocol is $1.4\times$ to $2.1\times$ faster than the projected times of the $2^{-30}$ setting and $2.7\times$ to $4.2\times$ faster than those of the $2^{-60}$ setting. The two protocols give different security guarantees. \cite{HeavyHitters} is secure against a malicious party, while our layer gives correctness with abort and at most one bit of leakage. The verification layer increases the running time by a factor of 1.9 to 2.4. At 10M elements, the sort takes 62.68\,s and the check 19.01\,s.
 
We evaluate our semi-honest sort in three applications.

\subsubsection{Heavy Hitters} \label{sec:heavyhitters}
Heavy hitters are the elements that occur at least $\threshold$ times in a dataset.
We adapt~\cite{HeavyHitters} to 256-bit values with a $0.1\%$ threshold and run our 64-bit $\gensortperm$ once per block, then permute all blocks. Following~\cite{HeavyHitters}, we sort the input and test for all positions whether a first occurrence is followed by $\threshold-1$ equal neighbours. We return the first occurrences with flags (Algorithm~\ref{alg:heavyhitters}).

\begin{table}[t]
\centering
\footnotesize
\setlength{\tabcolsep}{8pt}
\caption{Heavy hitters with 256-bit values (s)}
\label{tab:heavyhitters-combined}
\begin{tabular}{rccc}
\toprule
Size & Ours & \cite{HeavyHitters} & \cite{mastic} \\
\midrule
\multicolumn{4}{l}{\emph{LAN}} \\
100{,}000 & 2.549 & 1.556 & 8.271 \\
200{,}000 & 3.632 & 2.629 & 16.115 \\
400{,}000 & 6.314 & 5.189 & 34.523 \\
\midrule
\multicolumn{4}{l}{\emph{WAN}} \\
10{,}000 & 57.962 & -- & $\approx$38 \\
100{,}000 & 59.073 & -- & $\approx$105 \\
1{,}000{,}000 & 70.217 & -- & $\approx$747 \\
\bottomrule
\end{tabular}
\end{table}

% We calculate the first array, which indicates the first occurrences of elements, using the most significant bit ($\equals$) function.  As shown in line $3$ of Algorithm \ref{alg:heavyhitters}, we calculate the pairwise differences of the elements in the sorted array. If the adjacent elements are identical, the difference is $0$; otherwise, it is a negative value. Calculating the equality with $0$ returns an array of $1$s and $0$s where $1$s indicate the equality. In the resulting array, an index $i$ is $0$ if $i^{th}+1$ element is not the same, in other words, it is $0$ if it is the last element of the same value. Since we want to find the first elements only we take the inverse of this equality result and shift it as stated in line $5$ of Algorithm \ref{alg:heavyhitters}. Then, we proceed to calculate the array for finding the elements appearing more than threshold by calculating the difference between $j^{th}$ element and $(j+\threshold)^{th}$ element. Note that this check returns $0$ only if the compared pairs are equal, indicating that that particular element occurs at least $\threshold$ times; otherwise, it is a negative number. We now have Boolean arrays indicating the first occurrences of the elements and indices of the elements appearing at least $\threshold$ times along with the sorted array. Element-wise addition of these $2$ arrays results in the heavy hitters.  

Table~\ref{tab:heavyhitters-combined} reports LAN and WAN times against~\cite{HeavyHitters} and Mastic~\cite{mastic}. In LAN, \cite{HeavyHitters} is 1.2 to 1.6 times faster than our protocol on its own testbed, and the gap shrinks as the input grows. Our sort has a fixed cost per bit, which dominates for 256-bit values at these sizes. In LAN, our protocol is about 3.2 to 5.5 times faster than Mastic. In WAN (55\,ms round-trip time), the rounds of our sort dominate, so Mastic is about $1.5\times$ faster for 10K values, but our protocol is about $1.8\times$ faster at 100K and more than $10\times$ faster at 1M.

\subsubsection{AUC} In PPML, the labels of the test data are often sensitive, so the global AUC must be computed securely. We replace the pre-sorting and merging phases of the exact AUC-TIE protocol of~\cite{ppAURORA} with our sorting and report time and communication in Table~\ref{tab:auc}. 

 \begin{table}[t]
\footnotesize
\centering
\setlength{\tabcolsep}{6pt} % reduce column padding
\caption{AUC computation with ties compared with~\cite{ppAURORA}; $D$ is the number of data sources}
\label{tab:auc}
\begin{tabular}{crrrrrrr}
\toprule
 & & \multicolumn{2}{c}{Comm. (MB)} & \multicolumn{2}{c}{Sorting (s)} & \multicolumn{2}{c}{Total (s)} \\
\cmidrule(lr){3-4}\cmidrule(lr){5-6}\cmidrule(lr){7-8}
$D$ & Size & \cite{ppAURORA} & Ours & \cite{ppAURORA} & Ours & \cite{ppAURORA} & Ours \\
\midrule
3 & 64 & 3.22 & 0.34 & 1.63 & 0.50 & 2.23 & 1.02 \\
3 & 128 & 12.55 & 0.99 & 3.26 & 0.49 & 4.39 & 1.52 \\
3 & 256 & 50.28 & 1.99 & 6.52 & 0.50 & 8.71 & 2.53 \\
3 & 512 & 199.04 & 3.98 & 13.17 & 0.50 & 17.67 & 4.60 \\
3 & 1024 & 502.68 & 7.95 & 26.42 & 0.51 & 37.17 & 8.66 \\
2 & 1000 & 564.04 & 5.18 & 19.72 & 0.50 & 26.52 & 5.69 \\
4 & 1000 & 1622.60 & 10.35 & 41.26 & 0.51 & 53.73 & 11.43 \\
8 & 1000 & 7566.67 & 20.70 & 84.74 & 0.53 & 108.63 & 21.66 \\
\bottomrule
\end{tabular}
\end{table}

Our approach needs less communication and less time than~\cite{ppAURORA} in all settings. At $D{=}3$ and $m{=}512$, we send 3.98\,MB, while~\cite{ppAURORA} sends 199.04\,MB, which is about $50\times$ less. With more data sources, the gap grows to more than two orders of magnitude (20.70\,MB vs.\ 7566.67\,MB at $D{=}8$). The merge and sort phase is the main cost of~\cite{ppAURORA}, for example 26.42\,s against our 0.51\,s at $m{=}1024$, so our faster sort lowers the total time by up to $5\times$ at $D{=}8$.

\subsubsection{kNN Inference}\label{sec:knninference} kNN predicts the label of a query point from its $k$ nearest training points. To avoid a secure square root, we sort squared Euclidean distances. The proxies compute the distances, generate the sorting permutation with $\gensortperm$, apply it to the labels with $\applypermall$, and return the most frequent label of the top $k$ (Algorithm~\ref{alg:knn} in the appendix).

On MNIST~\cite{deng2012mnist} with a single query (Table~\ref{tab:knnbysize} in Appendix~\ref{appx:omittedfunc}), the total time grows only from 0.582\,s to 1.715\,s when the dataset grows $20\times$, from 1{,}000 to 20{,}000 points. Sorting takes most of the time for small datasets, and the distance computation, whose cost grows linearly, for large ones.
The FSS-based SecKNN~\cite{mpcknnieeetifs} on MP-SPDZ~\cite{mp-spdz} reports 7.645\,s for $N{=}5000$ training points, $d{=}80$ features and $k{=}5$ with two parties. For the same $N$ and $k$, our protocol takes 0.806\,s in total (Table~\ref{tab:knnbysize}), although MNIST has $d{=}784$ features, almost ten times more. The HE-based method of~\cite{Zuber2021EfficientHEknn} reports about 0.5 minutes per MNIST query. These works use other primitives and trust models, so this comparison is only approximate.

% We also compared our results with those from leading recent studies. \cite{Zuber2021EfficientHEknn} utilizes homomorphic encryption to implement a secure kNN classification. They report that processing 1 query on the MNIST model with 40 samples takes approximately 0.5 minutes. Another significant contribution by \cite{mpcknnieeetifs} introduces an FSS-based secure multi-party kNN classification scheme implemented using MP-SPDZ \cite{mp-spdz}. Their secure classification scheme, SecKNN, requires 7.645 seconds to execute using the Hamming distance in a two-party setting, with the sample dimension  d=80, the number of samples N=5000, and k=5. The execution time increases with the number of parties involved. Since we use a different cryptographic tool, we recognize that comparing our approach with these distinct cryptographic structures may not constitute a direct comparison. Still, we believe it offers valuable insights by providing an overview of how different privacy-preserving methodologies perform in the context of kNN classification. It allows us to illustrate the place our solution occupies among current privacy-preserving kNN solutions and to prove the performance of our proposal. 

\section{Conclusion}
We presented a three-party radix-sort protocol for 2-out-of-2 additive sharing whose primitives hide both the input data and the sorting permutation from the online helper. The protocol works natively over 64-bit rings and sorts ten million elements in 40.76 seconds, or 81.70 seconds with the optional verification layer. Except with a small probability, this layer gives correctness with abort against one deviating party, which learns at most one bit per run.

% \begin{credits}
% \subsubsection{\ackname} A bold run-in heading in small font size at the end of the paper is
% used for general acknowledgments, for example: This study was funded

% \subsubsection{\discintname}
% It is now necessary to declare any competing interests or to specifically
% state that the authors have no competing interests. Please place the
% statement with a bold run-in heading in small font size beneath the
% (optional) acknowledgments\footnote{If EquinOCS, our proceedings submission
% system, is used, then the disclaimer can be provided directly in the system.},
% for example: The authors have no competing interests to declare that are
% relevant to the content of this article. Or: Author A has received research
% grants from Company W. Author B has received a speaker honorarium from
% Company X and owns stock in Company Y. Author C is a member of committee Z.
% \end{credits}
% \begin{acks}
% This work was supported by ... (add funding and grant numbers here).
% \end{acks}

\bibliographystyle{ACM-Reference-Format}
\bibliography{sample-base}

@inproceedings{Bogdanov,
  title={A practical analysis of oblivious sorting algorithms for secure multi-party computation},
  author={Bogdanov, Dan and Laur, Sven and Talviste, Riivo},
  booktitle={Secure IT Systems: 19th Nordic Conference, NordSec 2014, Troms{\o}, Norway, October 15-17, 2014, Proceedings 19},
  year={2014},
  organization={Springer},
}

@inproceedings{HeavyHitters,
author = {Asharov, Gilad and Hamada, Koki and Ikarashi, Dai and Kikuchi, Ryo and Nof, Ariel and Pinkas, Benny and Takahashi, Katsumi and Tomida, Junichi},
title = {Efficient Secure Three-Party Sorting with Applications to Data Analysis and Heavy Hitters},
year = {2022},
isbn = {9781450394505},
publisher = {Association for Computing Machinery},
doi = {10.1145/3548606.3560691},
booktitle = {Proceedings of the 2022 ACM SIGSAC Conference on Computer and Communications Security},
series = {CCS '22}
}

@article{wagh2021falcon,
  title={Falcon: Honest-Majority Maliciously Secure Framework for Private Deep Learning},
  author={Wagh, Sameer and Tople, Shruti and Benhamouda, Fabrice and Kushilevitz, Eyal and Mittal, Prateek and Rabin, Tal},
  journal={Proceedings on Privacy Enhancing Technologies},
  volume={2021},
  number={1},
  pages={188--208},
  year={2021}
}

@inproceedings{mohassel2018aby3,
  title={ABY3: A mixed protocol framework for machine learning},
  author={Mohassel, Payman and Rindal, Peter},
  booktitle={Proceedings of the 2018 ACM SIGSAC conference on computer and communications security},
  year={2018}
}

@inproceedings{CompSort,
  title={Practically efficient multi-party sorting protocols from comparison sort algorithms},
  author={Hamada, Koki and Kikuchi, Ryo and Ikarashi, Dai and Chida, Koji and Takahashi, Katsumi},
  booktitle={Information Security and Cryptology--ICISC 2012: 15th International Conference, Seoul, Korea, November 28-30, 2012, Revised Selected Papers 15},
  year={2013},
  organization={Springer}
}

@article{byali2020flash,
  title={FLASH: Fast and Robust Framework for Privacy-preserving Machine Learning},
  author={Byali, Megha and Chaudhari, Harsh and Patra, Arpita and Suresh, Ajith},
  journal={Proceedings on Privacy Enhancing Technologies},
  year={2020}
}

@inproceedings{patra2020blaze,
  title={BLAZE: Blazing Fast Privacy-Preserving Machine Learning},
  author={Patra, Arpita and Suresh, Ajith},
  booktitle={Proceedings 2020 Network and Distributed System Security Symposium},
  year={2020},
  organization={Internet Society}
}

@misc{HonestMajority,
      author = {Koji Chida and Koki Hamada and Dai Ikarashi and Ryo Kikuchi and Naoto Kiribuchi and Benny Pinkas},
      title = {An Efficient Secure Three-Party Sorting Protocol with an Honest Majority},
      howpublished = {Cryptology ePrint Archive, Paper 2019/695},
      year = {2019},
      url = {https://eprint.iacr.org/2019/695}
}

@inproceedings{SecureGraph,
  title={Secure graph analysis at scale},
  author={Araki, Toshinori and Furukawa, Jun and Ohara, Kazuma and Pinkas, Benny and Rosemarin, Hanan and Tsuchida, Hikaru},
  booktitle={Proceedings of the 2021 ACM SIGSAC Conference on Computer and Communications Security},
  pages={610--629},
  year={2021}
}

@inproceedings{AKS,
  title={An {$O(n \log n)$} sorting network},
  author={Ajtai, Mikl{\'o}s and Koml{\'o}s, J{\'a}nos and Szemer{\'e}di, Endre},
  booktitle={Proceedings of the fifteenth annual ACM symposium on Theory of computing},
  pages={1--9},
  year={1983}
}

@inproceedings{Bitonic,
  title={Sorting networks and their applications},
  author={Batcher, Kenneth E},
  booktitle={Proceedings of the April 30--May 2, 1968, spring joint computer conference},
  pages={307--314},
  year={1968}
}

@inproceedings{Shell,
  title={Randomized shellsort: A simple oblivious sorting algorithm},
  author={Goodrich, Michael T},
  booktitle={Proceedings of the twenty-first annual ACM-SIAM symposium on Discrete Algorithms},
  pages={1262--1277},
  year={2010},
  organization={SIAM}
}

@inproceedings{ZigZag,
  title={Zig-zag sort: A simple deterministic data-oblivious sorting algorithm running in {$O(n \log n)$} time},
  author={Goodrich, Michael T},
  booktitle={Proceedings of the forty-sixth annual ACM symposium on Theory of computing},
  pages={684--693},
  year={2014}
}

@inproceedings{rotaru2019marbled,
  title={{MArBled} Circuits: Mixing Arithmetic and Boolean Circuits with Active Security},
  author={Rotaru, Dragos and Wood, Tim},
  booktitle={Progress in Cryptology -- INDOCRYPT 2019},
  series={Lecture Notes in Computer Science},
  volume={11898},
  pages={227--249},
  publisher={Springer},
  year={2019}
}

@inproceedings{orq,
  author = {Eli Baum and Sam Buxbaum and Nitin Mathai and Muhammad Faisal and Vasiliki Kalavri and Mayank Varia and John Liagouris},
  title = {{ORQ}: Complex Analytics on Private Data with Strong Security Guarantees},
  booktitle = {Proceedings of the ACM SIGOPS 31st Symposium on Operating Systems Principles (SOSP '25)},
  publisher = {ACM},
  year = {2025},
  doi = {10.1145/3731569.3764833}
}

@inproceedings{kei2026ssm,
  author = {Andes Y. L. Kei and Lucien K. L. Ng and Jack P. K. Ma and Sherman S. M. Chow},
  title = {Sort, Sweep, Mirror: Batch Private Interval Lookup with Logarithmic Cost},
  booktitle = {2026 IEEE Symposium on Security and Privacy (SP)},
  pages = {1937--1950},
  publisher = {IEEE},
  year = {2026},
  doi = {10.1109/SP63933.2026.00113}
}

@inproceedings{Yao,
  title={Protocols for secure computations},
  author={Yao, Andrew C},
  booktitle={23rd annual symposium on foundations of computer science (sfcs 1982)},
  pages={160--164},
  year={1982},
  organization={IEEE},
}

@article{cecilia,
title = {A privacy-preserving approach for cloud-based protein fold recognition},
journal = {Patterns},
volume = {5},
number = {9},
pages = {101023},
year = {2024},
issn = {2666-3899},
doi = {10.1016/j.patter.2024.101023},
author = {Ali Burak Ünal and Nico Pfeifer and Mete Akgün},
}

@article{hong2021efficient,
  title={Efficient sorting of homomorphic encrypted data with k-way sorting network},
  author={Hong, Seungwan and Kim, Seunghong and Choi, Jiheon and Lee, Younho and Cheon, Jung Hee},
  journal={IEEE Transactions on Information Forensics and Security},
  volume={16},
  pages={4389--4404},
  year={2021},
  publisher={IEEE}
}

@ARTICLE {hesortingselcan2021,
author = {G. S. Cetin and E. Savas and B. Sunar},
journal = {IEEE Transactions on Parallel And Distributed Systems},
title = {Homomorphic Sorting With Better Scalability},
year = {2021},
volume = {32},
number = {04},
issn = {1558-2183},
pages = {760-771},
doi = {10.1109/TPDS.2020.3030748},
publisher = {IEEE Computer Society},
address = {Los Alamitos, CA, USA},
month = {apr}
}

@inproceedings{Chatterjee2013AcceleratingSO,
  title={Accelerating Sorting of Fully Homomorphic Encrypted Data},
  author={Ayantika Chatterjee and Manisha Kaushal and Indranil Sengupta},
  booktitle={International Conference on Cryptology in India},
  year={2013},
  url={https://api.semanticscholar.org/CorpusID:30793554}
}

@misc{cryptoeprint:2015/981,
      author = {Ayantika Chatterjee and Indranil Sengupta},
      title = {Searching and Sorting of Fully Homomorphic Encrypted Data on Cloud},
      howpublished = {Cryptology ePrint Archive, Paper 2015/981},
      year = {2015},
      url = {https://eprint.iacr.org/2015/981}
}

@misc{cryptoeprint:2015/995,
      author = {Nitesh Emmadi and Praveen Gauravaram and Harika Narumanchi and Habeeb Syed},
      title = {Updates on Sorting of Fully Homomorphic Encrypted Data},
      howpublished = {Cryptology ePrint Archive, Paper 2015/995},
      year = {2015},
      url = {https://eprint.iacr.org/2015/995}
}

@inproceedings{ppAURORA,
  author = {Ali Burak {\"{U}}nal and Nico Pfeifer and Mete Akg{\"{u}}n},
  title = {{ppAURORA}: Privacy Preserving Area Under Receiver Operating Characteristic and Precision-Recall Curves},
  booktitle = {Network and System Security (NSS 2023)},
  series = {Lecture Notes in Computer Science},
  pages = {265--280},
  publisher = {Springer},
  year = {2023},
  doi = {10.1007/978-3-031-39828-5_15}
}

@article{mpcknnieeetifs,
  author = {Li, Zhi and Wang, Hao and Zhang, Songnian and Zhang, Wenying and Lu, Rongxing},
  title = {{SecKNN}: {FSS}-based Secure Multi-Party {KNN} Classification under General Distance Functions},
  journal = {IEEE Transactions on Information Forensics and Security},
  volume = {19},
  pages = {1326--1341},
  year = {2024},
  doi = {10.1109/TIFS.2023.3337940}
}

@article{Zuber2021EfficientHEknn,
  title={Efficient homomorphic evaluation of k-NN classifiers},
  author={Martin Zuber and Renaud Sirdey},
  journal={Proceedings on Privacy Enhancing Technologies},
  year={2021},
  volume={2021},
  pages={111 - 129},
  url={https://api.semanticscholar.org/CorpusID:231775630}
}

@inproceedings{mp-spdz,
    author = {Marcel Keller},
    title = {{MP-SPDZ}: A Versatile Framework for Multi-Party Computation},
    booktitle = {Proceedings of the 2020 ACM SIGSAC Conference on
    Computer and Communications Security},
    year = {2020},
    doi = {10.1145/3372297.3417872},
}

@inproceedings{aby2,
  title = {{ABY2.0}: Improved Mixed-Protocol Secure Two-Party Computation},
  author = {Arpita Patra and Thomas Schneider and Ajith Suresh and Hossein Yalame},
  booktitle = {30th USENIX Security Symposium (USENIX Security 21)},
  pages = {2165--2182},
  publisher = {USENIX Association},
  year = {2021}
}

@inproceedings{bitdeckikuchi,
  author       = {Ryo Kikuchi and
                  Dai Ikarashi and
                  Takahiro Matsuda and
                  Koki Hamada and
                  Koji Chida},
  editor       = {Willy Susilo and
                  Guomin Yang},
  title        = {Efficient Bit-Decomposition and Modulus-Conversion Protocols with
                  an Honest Majority},
  booktitle    = {Information Security and Privacy - 23rd Australasian Conference, {ACISP}
                  2018, Wollongong, NSW, Australia, July 11-13, 2018, Proceedings},
  series       = {Lecture Notes in Computer Science},
  volume       = {10946},
  pages        = {64--82},
  publisher    = {Springer},
  year         = {2018},
  doi          = {10.1007/978-3-319-93638-3\_5},
  bibsource    = {dblp computer science bibliography, https://dblp.org}
}

@incollection{DBLP:books/sp/17/Applebaum17,
  author       = {Benny Applebaum},
  editor       = {Yehuda Lindell},
  title        = {Garbled Circuits as Randomized Encodings of Functions: a Primer},
  booktitle    = {Tutorials on the Foundations of Cryptography},
  publisher    = {Springer International Publishing},
  year         = {2017},
  doi          = {10.1007/978-3-319-57048-8\_1},
  bibsource    = {dblp computer science bibliography, https://dblp.org}
}

@article{Jnsson2011SecureMS,
  title={Secure Multi-Party Sorting and Applications},
  author={Kristj{\'a}n Valur J{\'o}nsson and Gunnar Kreitz and Misbah Uddin},
  journal={IACR Cryptol. ePrint Arch.},
  year={2011},
  volume={2011},
  pages={122},
  url={https://api.semanticscholar.org/CorpusID:14288429}
}

@inproceedings{10.1145/3133956.3134065,
author = {Kolesnikov, Vladimir and Matania, Naor and Pinkas, Benny and Rosulek, Mike and Trieu, Ni},
title = {Practical Multi-party Private Set Intersection from Symmetric-Key Techniques},
year = {2017},
isbn = {9781450349468},
publisher = {Association for Computing Machinery},
address = {New York, NY, USA},
url = {https://doi.org/10.1145/3133956.3134065},
booktitle = {Proceedings of the 2017 ACM SIGSAC Conference on Computer and Communications Security},
pages = {1257–1272},
numpages = {16},
location = {Dallas, Texas, USA},
series = {CCS '17}
}

@inproceedings{10.1145/3338498.3358645,
author = {Hemenway Falk, Brett and Noble, Daniel and Ostrovsky, Rafail},
title = {Private Set Intersection with Linear Communication from General Assumptions},
year = {2019},
booktitle = {Proceedings of the 18th ACM Workshop on Privacy in the Electronic Society (WPES '19)},
isbn = {9781450368308},
publisher = {Association for Computing Machinery},
address = {New York, NY, USA},
doi = {10.1145/3338498.3358645},
pages = {14–25},
numpages = {12},
location = {London, United Kingdom},
series = {WPES'19}
}

@article{recordlink,
author = {Laud, Peeter and Pankova, Alisa},
year = {2018},
month = {10},
pages = {},
title = {Privacy-preserving record linkage in large databases using secure multiparty computation},
volume = {11},
journal = {BMC Medical Genomics},
doi = {10.1186/s12920-018-0400-8}
}

@article{deng2012mnist, 
  title={The mnist database of handwritten digit images for machine learning research}, 
  author={Deng, Li}, 
  journal={IEEE Signal Processing Magazine}, 
  volume={29}, 
  number={6}, 
  pages={141--142}, 
  year={2012}, 
  publisher={IEEE} 
}

@inproceedings{malkhi2004fairplay,
  title={Fairplay---A Secure Two-Party Computation System},
  author={Malkhi, Dahlia and Nisan, Noam and Pinkas, Benny and Sella, Yaron},
  booktitle={13th USENIX Security Symposium},
  pages={287--302},
  year={2004}
}

@inproceedings{damgaard2012multiparty,
  title={Multiparty computation from somewhat homomorphic encryption},
  author={Damg{\aa}rd, Ivan and Pastro, Valerio and Smart, Nigel and Zakarias, Sarah},
  booktitle={Annual Cryptology Conference},
  year={2012},
  organization={Springer}
}

@article{Kamara2011OutsourcingMC,
  title={Outsourcing Multi-Party Computation},
  author={Seny Kamara and Payman Mohassel and Mariana Raykova},
  journal={IACR Cryptol. ePrint Arch.},
  volume={2011},
  pages={272},
  year={2011},
  url={https://api.semanticscholar.org/CorpusID:12155660}
}

@INPROCEEDINGS{secureml,
  author={Mohassel, Payman and Zhang, Yupeng},
  booktitle={2017 IEEE Symposium on Security and Privacy (SP)}, 
  title={SecureML: A System for Scalable Privacy-Preserving Machine Learning}, 
  year={2017},
  doi={10.1109/SP.2017.12}}

@article{securenn,
  title={SecureNN: 3-party secure computation for neural network training},
  author={Wagh, Sameer and Gupta, Divya and Chandran, Nishanth},
  journal={Proceedings on Privacy Enhancing Technologies},
  year={2019}
}

@inproceedings{gmw,
author = {Goldreich, O. and Micali, S. and Wigderson, A.},
title = {How to play ANY mental game},
year = {1987},
isbn = {0897912217},
publisher = {Association for Computing Machinery},
address = {New York, NY, USA},
doi = {10.1145/28395.28420},
booktitle = {Proceedings of the Nineteenth Annual ACM Symposium on Theory of Computing},
pages = {218–229},
numpages = {12},
location = {New York, New York, USA},
series = {STOC '87}
}

@article{mastic,
  author = {Dimitris Mouris and Christopher Patton and Hannah Davis and Pratik Sarkar and Nektarios Georgios Tsoutsos},
  title = {Mastic: Private Weighted Heavy-Hitters and Attribute-Based Metrics},
  journal = {Proceedings on Privacy Enhancing Technologies},
  volume = {2025},
  number = {1},
  pages = {290--319},
  year = {2025},
  doi = {10.56553/popets-2025-0017}
}

@inproceedings{asterisk,
  author = {Banashri Karmakar and Nishat Koti and Arpita Patra and Sikhar Patranabis and Protik Paul and Divya Ravi},
  title = {Asterisk: Super-fast {MPC} with a Friend},
  booktitle = {2024 IEEE Symposium on Security and Privacy (SP)},
  pages = {542--560},
  publisher = {IEEE},
  year = {2024}
}

@inproceedings{song2024shuffle,
  author    = {Song, Xiangfu and Yin, Dong and Bai, Jianli and Dong, Changyu and Chang, Ee-Chien},
  title     = {Secret-Shared Shuffle with Malicious Security},
  year      = {2024},
  booktitle = {Proceedings of the 2024 Network and Distributed System Security Symposium (NDSS)},
  publisher = {Internet Society},
  doi       = {10.14722/ndss.2024.23061}
}

@inproceedings{agarwal2024fsssort,
  author    = {Agarwal, Amit and Boyle, Elette and Chandran, Nishanth and Gilboa, Niv and Gupta, Divya and Ishai, Yuval and Kelkar, Mahimna and Ma, Yiping},
  title     = {Secure Sorting and Selection via Function Secret Sharing},
  year      = {2024},
  publisher = {ACM},
  booktitle = {Proceedings of the 2024 ACM SIGSAC Conference on Computer and Communications Security (CCS '24)},
  doi       = {10.1145/3658644.3690359}
}

@inproceedings{araki2016,
  author    = {Toshinori Araki and Jun Furukawa and Yehuda Lindell and Ariel Nof and Kazuma Ohara},
  title     = {High-Throughput Semi-Honest Secure Three-Party Computation with an Honest Majority},
  booktitle = {Proceedings of the 2016 ACM SIGSAC Conference on Computer and Communications Security (CCS '16)},
  pages     = {805--817},
  year      = {2016}
}

@inproceedings{araki2017,
  author    = {Toshinori Araki and Assi Barak and Jun Furukawa and Tamar Lichter and Yehuda Lindell and Ariel Nof and Kazuma Ohara and Adi Watzman and Or Weinstein},
  title     = {Optimized Honest-Majority {MPC} for Malicious Adversaries -- Breaking the 1 Billion-Gate Per Second Barrier},
  booktitle = {2017 IEEE Symposium on Security and Privacy (SP)},
  pages     = {843--862},
  year      = {2017}
}

@inproceedings{chida2018,
  author    = {Koji Chida and Daniel Genkin and Koki Hamada and Dai Ikarashi and Ryo Kikuchi and Yehuda Lindell and Ariel Nof},
  title     = {Fast Large-Scale Honest-Majority {MPC} for Malicious Adversaries},
  booktitle = {Advances in Cryptology -- CRYPTO 2018},
  publisher = {Springer},
  year      = {2018}
}

@inproceedings{boyle2019,
  author    = {Elette Boyle and Niv Gilboa and Yuval Ishai and Ariel Nof},
  title     = {Practical Fully Secure Three-Party Computation via Sublinear Distributed Zero-Knowledge Proofs},
  booktitle = {Proceedings of the 2019 ACM SIGSAC Conference on Computer and Communications Security (CCS '19)},
  pages     = {869--886},
  year      = {2019}
}

@inproceedings{mohassel2006,
  author    = {Payman Mohassel and Matthew Franklin},
  title     = {Efficiency Tradeoffs for Malicious Two-Party Computation},
  booktitle = {Public Key Cryptography -- PKC 2006},
  publisher = {Springer},
  year      = {2006}
}

@inproceedings{huang2012,
  author    = {Yan Huang and Jonathan Katz and David Evans},
  title     = {Quid-Pro-Quo-tocols: Strengthening Semi-Honest Protocols with Dual Execution},
  booktitle = {2012 IEEE Symposium on Security and Privacy (SP)},
  year      = {2012}
}

@article{scql,
  author    = {Wenjing Fang and Shunde Cao and Guojin Hua and Junming Ma and Yongqiang Yu and Qunshan Huang and Jun Feng and Jin Tan and Xiaopeng Zan and Pu Duan and Yang Yang and Li Wang and Ke Zhang and Lei Wang},
  title     = {{SecretFlow-SCQL}: A Secure Collaborative Query Platform},
  journal   = {Proc. VLDB Endow.},
  volume    = {17},
  number    = {12},
  pages     = {3987--4000},
  year      = {2024},
  doi       = {10.14778/3685800.3685821}
}

\appendix

\section{Open Science}
The code of our implementation is available at \url{https://anonymous.4open.science/r/helper-assisted-sort-8274/}. Its README explains how to build the code and how to run each experiment of Section~\ref{sec:results}. The experiments use synthetic data, which the programs generate, and the public MNIST data set. We will release the code under an open-source license in a public repository.

%After the sorting process, 
\section{Ideal Functionalities and Security Proofs}\label{appx:security}
\subsection{Functionality Descriptions}\label{sec:semihonestsecanal}
This subsection gives the ideal functionalities for the protocols presented in Section~\ref{sec:Method}. These functionalities interact with parties $\mathcal{P}_0, \mathcal{P}_1$ and a simulator $\mathcal{S}$. Standard handling for corrupted parties is assumed: inputs for corrupted parties are provided by $\mathcal{S}$, and outputs for corrupted parties are sent to $\mathcal{S}$. The functionality notifies $\mathcal{S}$ when an honest party sends its input, without revealing the input.

\begin{Functionality}[t]
    \LinesNotNumbered
    \DontPrintSemicolon
    \SetKwInOut{Input}{Input}
    \SetKwInOut{Output}{Output}
    \SetKwFunction{algo}{$\func{\AtoB}$}
    \SetKwProg{myalg}{Functionality}{}{}
    \myalg{\algo{$(\text{sid})$}}{
    \scriptsize
        \textbf{Input:}\;
        \Indp
            1. Receives $(\text{share\_a0}, sid, \asharevector{\inp}{}{}{0}{})$ from $\mathcal{P}_0$.\;
            2. Receives $(\text{share\_a1}, sid, \asharevector{\inp}{}{}{1}{})$ from $\mathcal{P}_1$.\;
        \Indm
        \textbf{Computation:}\;
        \Indp
            1. Reconstructs the vector $\vec{a}$ where for each element $j \in [1,m]$, $a_j = (\langle a_j\rangle_{A_0} + \langle a_j\rangle_{A_1}) \pmod L$.\;
            2. For each $a_j \in \vec{a}$ (represented as a 64-bit string):\;
            \Indp
                -- Sample a uniformly random Boolean vector $\langle a_j\rangle_{B_0}$ from $\{0,1\}^{64}$.\;
                -- Compute $\langle a_j\rangle_{B_1} = a_j \oplus \langle a_j\rangle_{B_0}$.\;
            \Indm
            3. Let $\vec{\langle a \rangle}_{B_0}$ and $\vec{\langle a \rangle}_{B_1}$ be the resulting vectors of Boolean shares.\;
        \Indm
        \textbf{Output:}\;
        \Indp
            1. Sends $(\text{output\_b0}, sid, \vec{\langle a \rangle}_{B_0})$ to $\mathcal{P}_0$.\;
            2. Sends $(\text{output\_b1}, sid, \vec{\langle a \rangle}_{B_1})$ to $\mathcal{P}_1$.\;
        \Indm
    }
    \caption{Ideal Functionality for $\AtoB$}
    \label{func:a2b}
\end{Functionality}

\begin{Functionality}[h]
    \LinesNumberedHidden
    \DontPrintSemicolon
    \SetKwInOut{Input}{Input}
    \SetKwInOut{Output}{Output}
    \SetKwFunction{algo}{$\func{\BtoA}$}
    \SetKwProg{myalg}{Functionality}{}{}
    \myalg{\algo{$(\text{sid})$}}{
        \scriptsize
        \textbf{Input:}\;
        \Indp
            1. Receives $(\text{share\_b0}, sid, \bsharevector{\inp}{k}{}{0})$ from $\mathcal{P}_0$ (a vec. of single bit shares).\;
            2. Receives $(\text{share\_b1}, sid, \bsharevector{\inp}{k}{}{1})$ from $\mathcal{P}_1$ (a vec. of single bit shares).\;
        \Indm
        \textbf{Computation:}\;
        \Indp
            1. Reconstructs the bit vector $\vec{b}$ (denoted $\inpvec^k$ in input) where $j \in [1,m]$, $b_j = \langle b_j\rangle_{B_0} \oplus \langle b_j\rangle_{B_1}$.\;
            2. For each $b_j \in \vec{b}$:\;
            \Indp
                -- Sample an arithmetic share $\langle b_j\rangle_{A_0}$ uniformly at random from $\mathbb{Z}_{2^w}$.\;
                -- Compute $\langle b_j\rangle_{A_1} = (b_j - \langle b_j\rangle_{A_0}) \bmod 2^w$.\;
            \Indm
            3. Let $\vec{\langle b \rangle}_{A_0}$ and $\vec{\langle b \rangle}_{A_1}$ be the resulting vectors of arithmetic shares.\;
        \Indm
        \textbf{Output:}\;
        \Indp
            1. Sends $(\text{output\_a0}, sid, \vec{\langle b \rangle}_{A_0})$ to $\mathcal{P}_0$.\;
            2. Sends $(\text{output\_a1}, sid, \vec{\langle b \rangle}_{A_1})$ to $\mathcal{P}_1$.\;
        \Indm
    }
    \caption{Ideal Functionality for $\BtoA$}
    \label{func:b2a}
\end{Functionality}

\begin{Functionality}[ht]
    \LinesNotNumbered
    \DontPrintSemicolon
    \SetKwInOut{Input}{Input}
    \SetKwInOut{Output}{Output}
    \SetKwFunction{algo}{$\func{\applyperm}$}
    \SetKwProg{myalg}{Functionality}{}{}
    \myalg{\algo{$(\text{sid})$}}{
        \scriptsize
        \textbf{Input:}\;
        \Indp
            1. Receives $(\text{perm\_share0}, sid, \pshare{\permG}{}{}{0})$ from $\mathcal{P}_0$.\;
            2. Receives $(\text{perm\_share1}, sid, \pshare{\permG}{}{}{1})$ from $\mathcal{P}_1$.\;
            3. Receives $(\text{bit\_share0}, sid, \bsharevector{\inp}{k}{}{0})$ from $\mathcal{P}_0$ (Boolean shares of a bit vector $\vec{b}$).\;
            4. Receives $(\text{bit\_share1}, sid, \bsharevector{\inp}{k}{}{1})$ from $\mathcal{P}_1$ (Boolean shares of a bit vector $\vec{b}$).\;
        \Indm
        \textbf{Computation:}\;
        \Indp
            1. Reconstructs the permutation $\permG = \pshare{\permG}{}{}{0} \circ \pshare{\permG}{}{}{1}$.\;
            2. Reconstructs the bit vector $\vec{b}$ (denoted $\inpvec^k$ in input) where $j \in [1,m]$, $b_j = \langle b_j\rangle_{B_0} \oplus \langle b_j\rangle_{B_1}$.\;
            3. Computes the permuted bit vector $\vec{b}' = \permG^{-1} \circ \vec{b}$.\;
            4. For each $b'_j \in \vec{b}'$:\;
            \Indp
                -- Sample $\langle b'_j\rangle_{B_0}$ uniformly at random from $\{0,1\}$.\;
                -- Compute $\langle b'_j\rangle_{B_1} = b'_j \oplus \langle b'_j\rangle_{B_0}$.\;
            \Indm
            5. Let $\vec{\langle b' \rangle}_{B_0}$ and $\vec{\langle b' \rangle}_{B_1}$ be the resulting vectors of Boolean shares.\;
        \Indm
        \textbf{Output:}\;
        \Indp
            1. Sends $(\text{output\_b0}, sid, \vec{\langle b' \rangle}_{B_0})$ to $\mathcal{P}_0$.\;
            2. Sends $(\text{output\_b1}, sid, \vec{\langle b' \rangle}_{B_1})$ to $\mathcal{P}_1$.\;
        \Indm
    }
    \caption{Ideal Functionality for $\applyperm$}
    \label{func:applyperm}
\end{Functionality}

\begin{Functionality}[ht]
    \LinesNotNumbered
    \DontPrintSemicolon
    \SetKwInOut{Input}{Input}
    \SetKwInOut{Output}{Output}
    \SetKwFunction{algo}{$\func{\compperm}$}
    \SetKwProg{myalg}{Functionality}{}{}
    \myalg{\algo{$(\text{sid})$}}{
    \scriptsize
        \textbf{Input:}\;
        \Indp
            1. Receives $(\text{permG\_share0}, sid, \pshare{\permG}{}{}{0})$ from $\mathcal{P}_0$.\;
            2. Receives $(\text{permG\_share1}, sid, \pshare{\permG}{}{}{1})$ from $\mathcal{P}_1$.\;
            3. Receives $(\text{permC\_ashare0}, sid, \ashare{\permC}{}{}{0}{})$ from $\mathcal{P}_0$.\;
            4. Receives $(\text{permC\_ashare1}, sid, \ashare{\permC}{}{}{1}{})$ from $\mathcal{P}_1$.\;
        \Indm
        \textbf{Computation:}\;
        \Indp
            1. Reconstruct permutation $\permG = \pshare{\permG}{}{}{0} \circ \pshare{\permG}{}{}{1}$.\;
            2. Reconstruct perm. $\permC$ where $j \in [1,m]$, $\delta_j = (\langle \delta_j\rangle_{A_0} + \langle \delta_j\rangle_{A_1}) \bmod 2^w$.\;
            3. Compose the permutation $\vec{\Delta}_{new} = \permG \circ \permC$.\;
            4. Generate permutation shares of $\vec{\Delta}_{new}$: Sample a uniformly random permutation $\langle\vec{\Delta}_{new}\rangle_{P_0}$. Compute $\langle\vec{\Delta}_{new}\rangle_{P_1} = \langle\vec{\Delta}_{new}\rangle_{P_0}^{-1} \circ \vec{\Delta}_{new}$.\;
        \Indm
        \textbf{Output:}\;
        \Indp
            1. Sends $(\text{output\_perm0}, sid, \langle\vec{\Delta}_{new}\rangle_{P_0})$ to $\mathcal{P}_0$.\;
            2. Sends $(\text{output\_perm1}, sid, \langle\vec{\Delta}_{new}\rangle_{P_1})$ to $\mathcal{P}_1$.\;
        \Indm
    }
    \caption{Ideal Functionality for $\compperm$}
    \label{func:compperm}
\end{Functionality}

\begin{Functionality}[ht]
    \LinesNotNumbered
    \DontPrintSemicolon
    \SetKwInOut{Input}{Input}
    \SetKwInOut{Output}{Output}
    \SetKwFunction{algo}{$\func{\applypermall}$}
    \SetKwProg{myalg}{Functionality}{}{}
    \myalg{\algo{$(\text{sid})$}}{
        \scriptsize
        \textbf{Input:}\;
        \Indp
            1. Receives $(\text{perm\_share0}, sid, \pshare{\permG}{}{}{0})$ from $\mathcal{P}_0$.\;
            2. Receives $(\text{perm\_share1}, sid, \pshare{\permG}{}{}{1})$ from $\mathcal{P}_1$.\;
            3. Receives $(\text{val\_share0}, sid, \asharevector{\inp}{}{}{0}{})$ from $\mathcal{P}_0$.\;
            4. Receives $(\text{val\_share1}, sid, \asharevector{\inp}{}{}{1}{})$ from $\mathcal{P}_1$.\;
        \Indm
        \textbf{Computation:}\;
        \Indp
            1. Reconstructs the permutation $\permG = \pshare{\permG}{}{}{0} \circ \pshare{\permG}{}{}{1}$.\;
            2. Reconstructs $\inpvec$ where $a_j = (\langle a_j\rangle_{A_0} + \langle a_j\rangle_{A_1}) \pmod L$ $j \in [1,m]$.\;
            3. Computes the permuted vector $\vec{a}' = \permG^{-1} \circ \inpvec$.\;
            4. For each $a'_j \in \vec{a}'$:\;
            \Indp
                -- Sample $\langle a'_j\rangle_{A_0}$ uniformly at random from $\mathbb{Z}_{L}$.\;
                -- Compute $\langle a'_j\rangle_{A_1} = (a'_j - \langle a'_j\rangle_{A_0}) \pmod L$.\;
            \Indm
            5. Let $\vec{\langle a' \rangle}_{A_0}$ and $\vec{\langle a' \rangle}_{A_1}$ be the resulting vectors of arithmetic shares.\;
        \Indm
        \textbf{Output:}\;
        \Indp
            1. Sends $(\text{output\_a0}, sid, \vec{\langle a' \rangle}_{A_0})$ to $\mathcal{P}_0$.\;
            2. Sends $(\text{output\_a1}, sid, \vec{\langle a' \rangle}_{A_1})$ to $\mathcal{P}_1$.\;
        \Indm
    }
    \caption{Ideal Functionality for $\applypermall$}
    \label{func:applypermall}
\end{Functionality}

\subsection{Security and Correctness Proofs}
For a corrupted proxy, each primitive below realizes its functionality. For a corrupted $\helper$, some primitives share masks and the $\helper$ creates some of their output shares, so we prove the whole sort at once in Theorem~\ref{theorem:sort}. The parts of the proofs below for a corrupted $\helper$ are the steps of that argument.

All proofs below instantiate the simulation strategy of Lemma~\ref{lem:simstrategy}.

\begin{theorem}
The $\AtoB$ protocol (Section~\ref{sec:A2B}) securely realizes $F_{\AtoB}$ against a semi-honest proxy in the $F_{\boolsub}$-hybrid model.
\end{theorem}

\begin{proof}
By Lemma~\ref{lem:simstrategy}: a corrupted $\helper$ receives $m_i=\ashare{\inp}{}{}{i}{}+\ashare{\crn}{}{}{i}{}$, uniform since $\crn$ is hidden from it; a corrupted proxy receives the Boolean share $\langle\inp+\crn\rangle_{B_i}$ (uniform) and the $F_{\boolsub}$ output $\langle\inp\rangle_{B_i}$, supplied from $F_{\AtoB}$. 

\textbf{Correctness}: $\sum_i(\ashare{\inp}{}{}{i}{}+\ashare{\crn}{}{}{i}{})=\inp+\crn$. The $\helper$ reshares this as Boolean shares, and $\boolsub$ subtracts $\crn$ bitwise
to yield Boolean shares of $\inp$.
\end{proof}

\begin{theorem}
The $\BtoA$ protocol (Algorithm~\ref{alg:B2A}) securely realizes $F_{\BtoA}$ against a semi-honest proxy.
\end{theorem}

\begin{proof}
By Lemma~\ref{lem:simstrategy}: a corrupted $\helper$ receives $m_i=\langle\rho\rangle_{B_i}\oplus\langle b\rangle_{B_i}$. Here $m_0$ is uniform because of the fresh share $\langle\rho\rangle_{B_0}$, and $m_1$ is uniform given $m_0$, because $m_0\oplus m_1=\rho\oplus b$ and $\rho$ is hidden from the $\helper$. It returns arithmetic shares of $z[0]=m_0\oplus m_1$ and $z[1]=\overline{z[0]}$, shares of a bit uniform in its view. A corrupted proxy receives the arithmetic shares $\langle z[0]\rangle_{A_i},\langle z[1]\rangle_{A_i}$, supplied from $F_{\BtoA}$. 

\textbf{Correctness:} The $\helper$ returns arithmetic shares over $\mathbb{Z}_{2^w}$ of $z[0]=\rho\oplus b$ and $z[1]=\overline{\rho\oplus b}$. Since the common mask bit
$\rho$ is known to both proxies, they locally select
$b=(1-\rho)\,z[0]+\rho\,z[1]\pmod{2^w}$, recovering arithmetic shares of $b$.
\end{proof}

\begin{theorem}
The $\genperm$ protocol (Algorithm~\ref{alg:genSortPerm}) securely realizes $F_{\genperm}$ against a semi-honest proxy in the $F_{\mux}$-hybrid model.
\end{theorem}

\begin{proof}
Security follows from Lemma~\ref{lem:simstrategy}: the only interaction is the $F_{\mux}$ call, whose output share $\simu$ supplies from $F_{\genperm}$. All other steps are local. 

\textbf{Correctness} follows the stable-sort construction of~\cite{Bogdanov}. For a bit vector $\vec x$ of length $\arrlen$, build $\vec f$ of length $2\arrlen$ with $f_j=1-x_j$ and $f_{\arrlen+j}=x_j$, so the first half flags zeros and the second half flags ones. Let $\vec s$ be the prefix sum of $\vec f$. Then $s_j$ is the rank of $x_j$ among the zeros and $s_{\arrlen+j}$ its rank among the ones (offset by the total number of zeros). The multiplexer selects, for each $j$, $s_j$ if $x_j=0$ and $s_{\arrlen+j}$ if $x_j=1$, yielding the stable inverse sorting permutation $\vec\delta$. $F_{\mux}$ performs this selection on shared data.
\end{proof}

\begin{theorem}\label{thm:applyperm}
The protocol given in Algorithm \ref{alg:applyperm} ($\applyperm$) securely realizes the functionality $F_{\applyperm}$ in the presence of a semi-honest proxy.
\end{theorem}

\begin{proof}
By Lemma~\ref{lem:simstrategy}. A corrupted $\helper$ receives $\pshare{\permG'}{}{}{0}$ and $\perm{\comPerm}{\bsharevector{\inp'}{k}{}{0}}$ from $\party_0$, and $\pshare{\permG'}{}{}{1}$ and $\perm{\comPerm}{(\bsharevector{\inp}{k}{}{1}\oplus\bsharevector{u}{k}{}{1})}$ from $\party_1$. For a fixed $\vec\psi$, $\pshare{\permG'}{}{}{1}$ is a bijective function of $\vec\eta$, and for a fixed $\vec\eta$, $\pshare{\permG'}{}{}{0}$ is a bijective function of $\comPerm$. For a fixed $\comPerm$, the masked bits of $\party_0$ are a bijective function of $\rb$, and those of $\party_1$ are a bijective function of the fresh share of zero. So the joint distribution of these messages is the same for any fixed input shares, even though the $\helper$ knows $\pshare{\permG}{}{}{1}$ (it created this share in the previous $\compperm$). Since $\vec\psi$ is also used in $\compperm$ of the same round, we show the joint view of both in the proof of Theorem~\ref{thm:compperm}. The shares that the $\helper$ returns are its own randomness. A corrupted $\party_0$ receives only its share from the $\helper$, which $\simu$ derives from the output of $F_{\applyperm}$. A corrupted $\party_1$ also receives $\perm{\pshare{\permG}{}{{-1}}{0}}{\rb}$ from $\party_0$. This vector is uniform because $\rb$ is fresh, so $\simu$ samples it and then derives the share from the $\helper$ so that the output of $\party_1$ matches.

\textbf{Correctness:} the proxies set $\inp'=\vec b\oplus\rb$ and mask it under the common random permutation $\comPerm$. The $\helper$ reconstructs $\permG'=\perm{\perm{\comPerm}{\permG}}{\vec\psi}$ (here $\vec\eta$ cancels) and $\perm{\comPerm}{\inp'}$ and applies the inverse, obtaining $\sortedbits'=\perm{(\permG')^{-1}}{\perm{\comPerm}{\inp'}} =\perm{\vec\psi^{-1}}{\perm{\permG^{-1}}{(\vec b\oplus\rb)}}$, so $\comPerm$ cancels. The $\helper$ returns Boolean shares of $\sortedbits'$, and the proxies apply $\vec\psi$ to their shares. This gives shares of $\perm{\permG^{-1}}{(\vec b\oplus\rb)}= (\perm{\permG^{-1}}{\vec b})\oplus(\perm{\permG^{-1}}{\rb})$. $\party_1$ knows the residual term $\perm{\permG^{-1}}{\rb}$, since it computes it from $\perm{\pshare{\permG}{}{{-1}}{0}}{\rb}$, which it receives from $\party_0$, and its own share $\pshare{\permG}{}{{-1}}{1}$. $\party_1$ XORs this term with its share, and the proxies obtain shares of $\perm{\permG^{-1}}{\vec b}$.
Throughout, the masks hide $\permG$ and $\vec b$ from the $\helper$.
\end{proof}

\begin{theorem}\label{thm:compperm}
The protocol given in Algorithm \ref{alg:composeperm} ($\compperm$) securely realizes the functionality $F_{\compperm}$ (as defined in Functionality \ref{func:compperm}) in the presence of a semi-honest proxy.
\end{theorem}

\begin{proof}
\emph{Helper corrupted.} $\applyperm$ and $\compperm$ of the same round share masks, so we show their joint view. The $\helper$ receives $\pshare{\permG'}{}{}{0}=\perm{\comPerm}{\perm{\pshare{\permG}{}{}{0}}{\vec\eta}}$, $\pshare{\permG'}{}{}{1}=\perm{\perm{\vec\eta^{-1}}{\pshare{\permG}{}{}{1}}}{\vec\psi}$ and the two masked bit vectors in $\applyperm$, and the two shares of $\permC'$ in $\compperm$. We show that their joint distribution is the same for any fixed input shares, even if the $\helper$ knows them. (It does know $\pshare{\permG}{}{}{1}$, since it created this share in the previous call.) The share $\ashare{\permC'}{}{}{0}{}$ contains the fresh $\vec\zeta$, which is used nowhere else, so it is uniform and independent of the rest, and the other share is fixed by the sum. We take the other messages in the following order. The sum $\permC'=\perm{\vec\psi^{-1}}{\permC}$ is a bijective function of $\vec\psi$. For a fixed $\vec\psi$, $\pshare{\permG'}{}{}{1}$ is a bijective function of $\vec\eta$. For a fixed $\vec\eta$, $\pshare{\permG'}{}{}{0}$ is a bijective function of $\comPerm$. For a fixed $\comPerm$, the two bit vectors are bijective functions of $\rb$ and of the share of zero (Theorem~\ref{thm:applyperm}). All these masks are fresh, uniform and independent. So the joint distribution of the messages is independent of $\permG$, $\permC$, the bits and everything the $\helper$ saw before. $\simu$ samples them in the same way. The shares that the $\helper$ creates are its own randomness.

\emph{Proxy corrupted.} A proxy receives only its new share from the $\helper$. The $\helper$ picks the share of $\party_0$ as a uniform permutation, so both new shares are uniform permutations. $\simu$ computes the received message from the output share given by $F_{\compperm}$. It is $\perm{\comPerm}{\pshare{\permG_{new}}{}{}{0}}$ for $\party_0$ and $\pshare{\permG_{new}}{}{}{1}$ for $\party_1$.

\textbf{Correctness} follows by mask-tracing. The $\helper$ computes $\perm{\permG'}{\permC'}$, where $\vec\psi$ cancels, so it gets $\perm{\comPerm}{(\perm{\permG}{\permC})}$. $\party_0$ removes $\comPerm$ from its share, and the proxies obtain shares of $\perm{\permG}{\permC}$. The share of zero $\vec\zeta$ cancels in the sum.
\end{proof}

\begin{theorem}
The protocol given in Algorithm \ref{alg:applypermall} ($\applypermall$) securely realizes the functionality $F_{\applypermall}$ in the presence of semi-honest adversaries.
\end{theorem}

\begin{proof} 
$\applypermall$ follows $\applyperm$, but it works on arithmetic shares in $\mathbb{Z}_{L}$ and uses an additive mask $\rn$, uniform over $\mathbb{Z}_{L}$, instead of the bit mask. A corrupted $\helper$ receives $\perm{\comPerm}{\pshare{\permG}{}{}{0}}$, which is a bijective function of the fresh $\comPerm$, and $\pshare{\permG}{}{}{1}$, which it created itself in the last $\compperm$, so this share is fixed by its earlier view. For a fixed $\comPerm$, the masked input share of $\party_0$ is a bijective function of $\rn$, and that of $\party_1$ is a bijective function of the share of zero. So these messages are uniform given the earlier view of the $\helper$ (Lemma~\ref{lem:simstrategy}). A corrupted $\party_1$ receives $\perm{\pshare{\permG}{}{{-1}}{0}}{\rn}$, which is uniform since $\rn$ is fresh, and its share from the $\helper$. A corrupted $\party_0$ receives only its share from the $\helper$. $\simu$ handles these messages as in Theorem~\ref{thm:applyperm}. The $\helper$ knows the share $\asharevector{v}{}{}{0}{}$ that it created for $\party_0$, but the proxies add the fresh share of zero $\vec\zeta$, so their output shares are uniform given the view of the $\helper$, as $F_{\applypermall}$ requires. Correctness also follows as in Theorem~\ref{thm:applyperm}, with XOR replaced by addition: the $\helper$ gets $\perm{\permG^{-1}}{(\inpvec+\rn)}$, $\party_1$ subtracts $\perm{\permG^{-1}}{\rn}$, and $\vec\zeta$ cancels.
\end{proof}

\begin{theorem}\label{theorem:GenSortPermAll}
The protocol given in Algorithm \ref{alg:GenSortPermAll} ($\gensortperm$) securely realizes the functionality $F_{\gensortperm}$ (which, on input Boolean shares of a vector $\vec{a}$ and permutation shares of an initial permutation $\vec{\Delta}_{init}$, computes the overall inverse sorting permutation $\vec{\Delta}_{final}$ and outputs its permutation shares) in the presence of a semi-honest proxy, in the $F_{\applyperm}$, $F_{\BtoA}$, $F_{\genperm}$, and $F_{\compperm}$ hybrid model.
\end{theorem}

\begin{proof}
$\gensortperm$ runs $\applyperm$, $\BtoA$, $\genperm$ and $\compperm$ for each of the $\numbit$ bits, composing per-bit permutations into $\vec{\Delta}_{final}$. Security follows by the hybrid argument: each call is replaced by its ideal functionality (Lemma~\ref{lem:simstrategy}), and the proxies' remaining steps are local. For a corrupted $\helper$ we do not rely on the hybrid argument alone, since the $\helper$ knows the share of $\party_1$ that it created in the previous $\compperm$. Lemma~\ref{lem:simstrategy} covers its joint view over all calls and shows that this view can be simulated without the inputs, because each call uses fresh masks.

\textbf{Correctness} follows from the stable sort applied bit-by-bit from least to most significant, which produces a stable sort of $\vec a$~\cite{Bogdanov}.
\end{proof}

\begin{theorem} \label{theorem:sort}
    The protocol given in Section \ref{sec:SortingProtocol} securely realizes the functionality $\func{\app}$ in the presence of semi-honest adversaries.
\end{theorem}

\begin{proof} 
The protocol invokes $\gensortperm$ to obtain the sorting permutation and $\applypermall$ to apply it. For a corrupted proxy, security follows by composition in the $(\func{\gensortperm},\func{\applypermall})$-hybrid model (Lemma~\ref{lem:simstrategy}). For a corrupted $\helper$, we do not use composition, because $\applyperm$ and $\compperm$ of one round share masks and the $\helper$ creates some intermediate shares, such as the share of $\party_1$ of $\vec\Delta$ and the shares of the permuted bits. Instead, we use Lemma~\ref{lem:simstrategy} for the whole sort. Every message that the $\helper$ receives is uniform given its earlier view, or it was created by the $\helper$ itself, so $\simu$ samples the view without the input. The output shares contain the fresh share of zero $\vec\zeta$ of $\applypermall$, so they are uniform given this view and add up to $\mathrm{sort}(\inpvec)$, as in $\func{\app}$. 

\textbf{Correctness} is immediate, as applying $\vec\Delta^{-1}$ to $\vec a$ yields $\mathrm{sort}(\vec a)$. \end{proof}

% \begin{proof}
%     Similar to the Theorem \ref{theorem:GenSortPermAll}, the security is proved by the hybrid argument. Simulation can be done by composing $\func{\gensortperm}$ and $\func{\applypermall}$ simulators.

%     Based on the hybrid model, we can state that our sorting method correctly performs the secure sorting since it utilizes the methods $\gensortperm$ and $\applypermall$ which are already proven to be correct. 
% \end{proof}

\subsection{Bound for the Check of the Random Bits}\label{appx:dabitbound}
Consider one round with $N=\beta\arrlen+64$ random bits. For a dealt bit $j$ with XOR value $t_j$ and arithmetic value $A_j$, let $E_j=(-1)^{t_j}(A_j-t_j)$ be its error, so the bit is correct exactly when $E_j=0$. For a pair $t,\tilde t$ of a group with $d=t\oplus\tilde t$, the check $\tilde A=A$ if $d=0$ and $\tilde A=1-A$ if $d=1$ holds exactly when $\tilde E=E$. So a group passes exactly when all its bits have the same error, and an opened bit passes exactly when its error is zero. The values $d$ are fixed by the XOR shares, and the hash of the $\helper$ must match them. Assume that the $\helper$ distributes $q\geq 1$ faulty random bits. All checks pass only if none of them is opened and they fill complete groups, so $q=k\beta$ for some $k\geq 1$. The order is uniform, and the $\helper$ learns it only after both proxies have received all its bits. So this happens with probability at most $P(k)=\binom{\arrlen}{k}/\binom{N}{k\beta}$. This is largest at $k=1$, which gives $P(1)=\arrlen/\binom{N}{\beta}$. To see this, write $P(k)=A(k)B(k)$ with $A(k)=\binom{\arrlen}{k}/\binom{\beta\arrlen}{\beta k}$ and $B(k)=\binom{\beta\arrlen}{\beta k}/\binom{N}{\beta k}=\prod_{i=0}^{\beta k-1}\frac{\beta\arrlen-i}{N-i}$. Every factor of $B(k)$ is smaller than one, so $B(k)$ decreases with $k$. Further, $A(k)=A(\arrlen-k)$, and
\[
\frac{A(k+1)}{A(k)}=\frac{\beta(\arrlen-k)}{\beta(\arrlen-k)-\beta+1}\prod_{i=1}^{\beta-1}\frac{\beta k+i}{\beta(\arrlen-k)-i+1}.
\]
Every factor grows with $k$, so this ratio grows with $k$. Hence $A(k)$ first decreases and then increases, and for $1\leq k\leq\arrlen-1$ it is largest at $k=1$ and $k=\arrlen-1$, which give the same value. So $P(k)\leq A(1)B(1)=P(1)$ for these $k$. For $k=\arrlen$, $P(\arrlen)=1/\binom{N}{64}\leq 1/\binom{N}{\beta}\leq P(1)$, since $\beta\leq 64\leq N/2$ when $\beta\arrlen\geq 64$. If all bits have the same nonzero error, every group passes, but every opened bit fails. A union bound over the $64$ rounds gives at most $64\arrlen/\binom{\beta\arrlen+64}{\beta}$. We take the smallest $\beta$ for which this is at most $2^{-40}$. This gives $\beta=4$ for $\arrlen=10^6$ ($2^{-57.2}$), and $\beta=3$ for $\arrlen=5\cdot 10^6$ ($2^{-40.7}$) and for $\arrlen=10^7$ ($2^{-42.7}$).

\subsection{Communication of the Verification Layer}\label{appx:vcost}
The verification layer adds the following cost to the semi-honest protocol. The data owners send two extra $\numbit$-bit values per item to each proxy and a few seeds to the $\helper$. The resharing costs one $\numbit$-bit value per item for each proxy and one round. In the check, the $\AtoB$ needs about $2\numbit$ AND gates per item, the comparison about $\numbit$ AND gates per pair, and the OR about one AND gate per item. The multiset test needs $2(\arrlen-1)$ multiplications in $\mathbb{F}_{2^{\lambda}}$ and $\lambda$ more AND gates. In replicated sharing, an AND gate costs one bit per party and a field multiplication costs $\lambda$ bits per party~\cite{araki2016}. For $\numbit=64$ and $\lambda=128$, each party sends about $510$ bits per item without the verification overhead. In our implementation, the check uses $190$ AND gates and $6$ field multiplications per item, and the cut-and-choose uses buckets of size $3$. Each party then sends about $2{,}730$ bits per item, which is $341$\,MB for $10^6$ items and $3.4$\,GB for $10^7$ items. Most of it, about $1{,}710$ bits per item, comes from the verification of the AND gates. The check takes $214$ to $343$ rounds for $10^6$ to $10^7$ items. The number grows with $\arrlen$, because the triples are generated and checked in chunks, with one round per chunk, and the product tree of the multiset test has depth $\lceil\log\arrlen\rceil$. Inside the sort, the layer changes $\BtoA$, the $\mux$ and $\compperm$. Per round and item, $\BtoA$ now sends one bit in each direction between the proxies instead of $2w+2$ bits. The random bits cost $\beta$ elements of $w$ bits from the $\helper$ and $2(\beta-1)$ bits for their check, plus a random value and a SHA-256 hash per round. In $\compperm$, the proxies send their masked permutation shares again, which adds $2\arrlen w$ bits per round.

\section{Building Block Details} \label{appx:omittedfunc}

\subsection{Heavy Hitters}\label{appx:heavyhitters}
Algorithm~\ref{alg:heavyhitters} gives the heavy hitters computation of Section~\ref{sec:heavyhitters}. Each value has $n_b$ blocks of 64 bits, with $n_b=4$ for 256-bit values. Here $\msb$ is the secure protocol of the framework~\cite{cecilia}: it takes arithmetic shares of a value and returns arithmetic shares in $\mathbb{Z}_L$ of its most significant bit. A public constant, such as $1$ or $\threshold-2$, is added only to the share of $\party_0$. We first sort the input (line~1). For each pair of neighbours and each block, the proxies compute the difference $d$ (line~2). A difference is zero exactly when the $\msb$ of $d$ and the $\msb$ of $-d$ are both zero. This also holds for $d=2^{63}$, where both are one. So $w^j$ is one exactly when items $j$ and $j+1$ are equal in all blocks (line~3). The proxies compute all these $\msb$s in one batch and the products with $\mul$ in a tree. The vector $f$ marks the first occurrence of each value (line~4). The $\threshold$ items from position $j$ on hold a single value exactly when their $\threshold-1$ neighbour pairs are all equal, that is, when $v^j=\threshold-1$ (line~5). The proxies compute $v^j$ locally from prefix sums of $w$. Since $v^j\leq\threshold-1$, the value $(\threshold-2)-v^j$ is negative exactly in this case, so one $\msb$ gives the test (line~6). Then $h^j$ is one exactly when position $j$ is the first occurrence of a value that occurs at least $\threshold$ times. The proxies return the flags and the products $h^j\inp^j$ (line~7). The flags show which outputs are heavy hitters, so a heavy hitter with value zero is not lost.

\begin{algorithm}[ht]
    \LinesNumbered
    \DontPrintSemicolon
    \SetKwInOut{Input}{input}\SetKwInOut{Output}{output}
    \SetKwFunction{algo}{$\hh$}
    \SetKwProg{myalg}{Algorithm}{}{}
    \myalg{\algo{}}{
    \Input{$\party_0$ and $\party_1$ hold $\asharevector{\inp}{}{}{0}{}$ and $\asharevector{\inp}{}{}{1}{}$, respectively, where each value $\inp^j$ has $n_b$ blocks $\inp^{j,1},\dots,\inp^{j,n_b}$ of 64 bits, and the threshold $\threshold$}
    \Output{Secret shares of a flag $h^j$ for each position and of $h^j\inp^j$, where $h^j=1$ exactly at the first occurrence of each value that appears at least $\threshold$ times in $\inpvec$}
    $\asharevector{\inp}{}{}{i}{} \gets \app(\asharevector{\inp}{}{}{i}{})$\;
    $\asharevector{d}{}{}{i}{j,b} \gets \asharevector{\inp}{}{}{i}{j+1,b} - \asharevector{\inp}{}{}{i}{j,b}$, for $1 \le j < \arrlen$ and $1\le b\le n_b$\;
    $\asharevector{w}{}{}{i}{j} \gets \prod_{b=1}^{n_b}\bigl(1-\msb(\asharevector{d}{}{}{i}{j,b})\bigr)\bigl(1-\msb(-\asharevector{d}{}{}{i}{j,b})\bigr)$, with $\mul$, for $1 \le j < \arrlen$\;
    $\asharevector{f}{}{}{i}{1} \gets 1$ and $\asharevector{f}{}{}{i}{j+1} \gets 1- \asharevector{w}{}{}{i}{j}$, for $1 \le j < \arrlen$\;
    $\asharevector{v}{}{}{i}{j} \gets \sum_{t=j}^{j+\threshold-2}\asharevector{w}{}{}{i}{t}$, for $1 \le j \le \arrlen-\threshold+1$\;
    $\asharevector{h}{}{}{i}{j} \gets \mul\bigl(\asharevector{f}{}{}{i}{j}, \msb((\threshold-2)-\asharevector{v}{}{}{i}{j})\bigr)$, for $1 \le j \le \arrlen-\threshold+1$\;
    return $\asharevector{h}{}{}{i}{j}$ and $\mul(\asharevector{h}{}{}{i}{j}, \asharevector{\inp}{}{}{i}{j,b})$ for $1 \le j \le \arrlen-\threshold+1$ and $1\le b\le n_b$; all other flags are $0$
    }
    \caption{Heavy Hitters Computation}
    \label{alg:heavyhitters}
\end{algorithm}

\subsection{kNN Inference}
Algorithm~\ref{alg:knn} gives the kNN inference of Section~\ref{sec:knninference}, and Table~\ref{tab:knnbysize} gives its running time for different dataset sizes. The proxies take the feature-wise differences from the query, and square and sum them (lines~1--2). They convert the distances into Boolean shares (line~3), generate the sorting permutation with $\gensortperm$ (line~4), and apply it to the labels with $\applypermall$ (line~5). The labels are one-hot, with class $c$ at bit $63-c$. For each class $c$, the proxies shift the top $k$ labels by $c$ bits and add their $\msb$s, which gives the number of votes for $c$ (line~6). Finally, they return the class with the most votes with $\mathsf{ArgMax}$ (line~7).

\begin{table}[t]
 \centering
\footnotesize
\caption{kNN inference time (s) for different dataset sizes}
\label{tab:knnbysize}
\begin{tabular}{rccccc}
\toprule
Size  & $k$ & Distance Calculation & Sorting & Prediction & Total \\
\midrule
1000  & 5          & 0.064         & 0.483     & 0.034      & 0.582 \\
5000  & 5          & 0.287         & 0.486     & 0.034      & 0.806 \\
10000 & 5          & 0.565         & 0.511     & 0.034      & 1.110 \\
15000 & 5          & 0.854         & 0.528     & 0.034      & 1.416 \\
20000 & 5          & 1.136         & 0.544     & 0.034      & 1.715 \\
\bottomrule
\end{tabular}
\end{table}

\begin{algorithm}[ht]
    \DontPrintSemicolon
    \SetKwInOut{Input}{input}\SetKwInOut{Output}{output}
    \LinesNumbered
    \SetKwFunction{algo}{$\knn$}
    \SetKwProg{myalg}{Algorithm}{}{}
    \myalg{\algo{}}{
    \Input{$\party_i$ holds the training data $\asharevector{X}{}{}{i}{}$, one-hot labels $\asharevector{\labels}{}{}{i}{}$ (class $c$ is bit $63-c$), query features $\asharevector{\query}{}{}{i}{}$, the parameter $\neighbours$ and the number of classes $n_c$}  
    \Output{Secret shares of the most frequent class of the $\neighbours$ nearest neighbours}   
    $\asharevector{\difference}{}{}{i}{} \gets (\asharevector{X}{}{}{i}{} - \asharevector{\query}{}{}{i}{})$\;
    $\asharevector{\distance}{}{}{i}{} \gets$ sum of $\mul(\asharevector{\difference}{}{}{i}{}, \asharevector{\difference}{}{}{i}{})$ over the features\;
    $\bsharevector{\distance}{}{}{i}{} \gets \AtoB(\asharevector{\distance}{}{}{i}{})$\;
    $\pshare{\permG}{}{}{i}{} \gets \gensortperm(\bsharevector{\distance}{}{}{i}{}) $\;
    $\asharevector{\labels}{}{}{i}{} \gets \applypermall(\pshare{\permG}{}{}{i}{}, \asharevector{\labels}{}{}{i}{}) $\;
    $\ashare{{s_c}}{}{}{i}{} \gets \sum_{j=1}^{\neighbours}\msb(\asharevector{\labels}{}{}{i}{j}\ll c)$, for $0\le c<n_c$\;
    return $\mathsf{ArgMax}(\ashare{{s_0}}{}{}{i}{},\dots,\ashare{{s_{n_c-1}}}{}{}{i}{})$
    }
    \caption{kNN Inference Computation}
    \label{alg:knn}
\end{algorithm}

\subsection{Boolean Subtraction}\label{appx:Booleansub}
\begin{algorithm}[t]
    \DontPrintSemicolon
    \SetKwInOut{Input}{input}
    \SetKwInOut{Output}{output}
    \SetKwFunction{Protocol}{$\boolsub$}
    \SetKwProg{myalg}{Algorithm}{}{}
    \myalg{\Protocol{}}{
        \Input{$\party_i$ holds Boolean shares $\bshare{\inp}{k}{}{i}$ and $\bshare{b}{k}{}{i}$ of the bits of $\inp$ and $b$, $k \in \{0,\dots,\numbit-1\}$}
        \Output{Boolean shares of the difference bits $d^{k}$ of $\inp - b$}
        $\party_0$ and $\party_1$ set $\bshare{c}{0}{}{i} \gets 0$ and compute the following for $k = 0, \dots, \numbit-1$\;
        $\bshare{\bar{\inp}}{k}{}{0} \gets \bshare{\inp}{k}{}{0}$, $\bshare{\bar{\inp}}{k}{}{1} \gets \bshare{\inp}{k}{}{1} \oplus 1$ \Comment{shares of the complement of the bit $\inp^{k}$}\;
        $\bshare{\inp'}{k}{}{i} \gets \xor{\bshare{\bar{\inp}}{k}{}{i}}{\bshare{c}{k}{}{i}}$ \Comment{c is the borrow bit}\;
        $\bshare{\inp''}{k}{}{i} \gets \xor{\bshare{b}{k}{}{i}}{\bshare{c}{k}{}{i}}$\;
        $\bshare{d}{k}{}{i} \gets \bshare{\inp}{k}{}{i} \oplus \bshare{b}{k}{}{i} \oplus \bshare{c}{k}{}{i}$ \Comment{difference bit}\;
        $\bshare{c}{k+1}{}{i} \gets \mathrm{And}(\bshare{\inp''}{k}{}{i}, \bshare{\inp'}{k}{}{i}) \oplus \bshare{c}{k}{}{i}$ \Comment{new borrow bit}\;
    }
    \caption{Boolean Subtraction}
    \label{alg:BoolSub}
\end{algorithm}

Algorithm~\ref{alg:BoolSub} shows a standard Boolean subtraction circuit in our setting. The same circuit is also used in~\cite{aby2}. A Boolean subtraction circuit performs subtraction bit by bit on two binary values, using the input bits and the borrow bit from the previous step. The circuit has two outputs: the difference bit $d^k$ and the borrow bit $c^{k+1}$, which is the input borrow of the next step.

The difference and borrow bits are: 
$
d = a\oplus b\oplus c$ and $c' = ((\bar{a} \oplus c) \cdot (b \oplus c)) \oplus c$, where $a$, $b$, and $c$ are single-bit values and $\bar{a}=1\oplus a$ is the complement of $a$. Here, $d$ represents the difference bit, and $c'$ represents the new borrow bit. The difference bit is computed locally with XOR. The borrow bit needs one AND gate, which the proxies compute with a Beaver triple. 

\subsection{Multiplexer} \label{appx:mux}
We use the $\mux$ of the framework~\cite{cecilia} in the generation of the sorting permutation. It selects one of two shared values based on a shared bit, and it uses the randomized encoding of multiplication~\cite{DBLP:books/sp/17/Applebaum17}. The proxies compute fresh shares of $z = x-b(x-y)$, which expands as follows.
\begin{flalign}\label{eq:mux}
z =  x-b(x-y) \nonumber &= \ashare{x}{}{}{0}{} + \ashare{x}{}{}{1}{} -\ashare{b}{}{}{0}{}(\ashare{x}{}{}{0}{}-\ashare{y}{}{}{0}{})\\ 
  &-\ashare{b}{}{}{1}{}(\ashare{x}{}{}{1}{}-\ashare{y}{}{}{1}{}) - \ashare{b}{}{}{0}{}(\ashare{x}{}{}{1}{}-\ashare{y}{}{}{1}{}) \nonumber \\ &- \ashare{b}{}{}{1}{}(\ashare{x}{}{}{0}{}-\ashare{y}{}{}{0}{}) \nonumber
\end{flalign}
The proxies compute $\ashare{b}{}{}{0}{}(\ashare{x}{}{}{0}{}-\ashare{y}{}{}{0}{})$ and $\ashare{b}{}{}{1}{}(\ashare{x}{}{}{1}{}-\ashare{y}{}{}{1}{})$ locally, and the $\helper$ helps with the two cross terms. For each item, $\party_0$ and $\party_1$ draw four common random values $r_1,\dots,r_4$, which the $\helper$ does not know. $\party_0$ sends $\ashare{b}{}{}{0}{}+r_1$ and $(\ashare{x}{}{}{0}{}-\ashare{y}{}{}{0}{})+r_4$ to the $\helper$, and $\party_1$ sends $(\ashare{x}{}{}{1}{}-\ashare{y}{}{}{1}{})+r_2$ and $\ashare{b}{}{}{1}{}+r_3$. The $\helper$ multiplies the first values of the two proxies, multiplies their second values, and adds the two products. It masks this sum with a value from a seed that it shares with one proxy and sends it to the other proxy. The first proxy uses the mask as its share. Each proxy then removes locally the terms with $r_1,\dots,r_4$ that it can compute, so that the shares add up to $z$. The $\helper$ sees only values masked with $r_1,\dots,r_4$, and its only message is a share of the output. So a deviating $\helper$ can only add an error of its choice to each output, and it chooses these errors without knowing the data. In the verified mode, the proxies draw $r_1,\dots,r_4$ independently from a fresh seed and shuffle the items before the $\mux$ (Section~\ref{sec:malicioussec}).

\subsection{Multiplication}\label{appx:mul}
The multiplication of the framework follows SecureML~\cite{secureml} and uses Beaver triples. Let $(a,b,c)$ with $c = a \cdot b$ be a multiplication triple, and let $\ashare{a}{}{}{i}{}$, $\ashare{b}{}{}{i}{}$ and $\ashare{c}{}{}{i}{}$ be its shares. To compute $\ashare{z}{}{}{i}{} = \ashare{x\cdot y}{}{}{i}{}$, the proxies first compute $\ashare{e}{}{}{i}{} = \ashare{x}{}{}{i}{} - \ashare{a}{}{}{i}{}$ and $\ashare{f}{}{}{i}{} = \ashare{y}{}{}{i}{} - \ashare{b}{}{}{i}{}$ and then reconstruct the $e$ and $f$ values. Finally, each proxy computes $\ashare{z}{}{}{i}{} = i\cdot e\cdot f + f\cdot\ashare{a}{}{}{i}{} + e\cdot \ashare{b}{}{}{i}{} + \ashare{c}{}{}{i}{}$. For more details please refer to \cite{secureml}.

\end{document}